\documentclass[twocolumn, 10pt, aps, superscriptaddress, showpacs, prb, citeautoscript, longbibliography]{revtex4-2}

\usepackage[ngerman, english]{babel}   
\usepackage[utf8]{inputenc}
\usepackage{lmodern}
\usepackage{amssymb}
\usepackage{amsmath}
\usepackage{graphicx}
\usepackage{diagbox} % for making diagonally-split cells in tables
\usepackage{hhline}  % for interrupting horizontal and vertical lines in tables

\usepackage{xr} % for equation and figure numbers
\usepackage{xcite} % for bibliography
\usepackage[usenames,dvipsnames]{xcolor} % text colors
\usepackage[colorlinks, citecolor={blue}, urlcolor={blue}, linkcolor={blue},hypertexnames=false]{hyperref}

\graphicspath{{figures/}} % Directory in which figures are stored

\usepackage{tabularx}                    % tables with manually set width
\usepackage{multirow, bigdelim}  % combine multiple rows in table, big delimiters
\usepackage{longtable}
\usepackage{makecell}                   % multi-line cells
\usepackage{cellspace}

\usepackage{mdwlist}      % list handling

\usepackage{verbatim}       % environment for interpreting all symbols as text, in tt font
\usepackage{bm}
\usepackage{bbm}              % double 1 for unit matrix \bbm{1}
\usepackage{dsfont}			% double 1 for unit matrix \mathds{1}
\usepackage{nicefrac}        % fractions with diagonal slash
\usepackage[vcentermath]{youngtab} % Young tableaux
\usepackage{cancel}

\usepackage{etoolbox} % if-conditions in newcommand

\usepackage{dcolumn}

\newcolumntype{L}[1]{>{\raggedright\arraybackslash}p{#1}} % linksbündig mit Breitenangabe
\newcolumntype{C}[1]{>{\centering\arraybackslash}p{#1}} % zentriert mit Breitenangabe
\newcolumntype{R}[1]{>{\raggedleft\arraybackslash}p{#1}} % rechtsbündig mit Breitenangabe
\renewcommand{\Re}{\mathrm{Re}}

\newcommand{\bk}{\mathbf k}
\newcommand{\bq}{\mathbf q}
\newcommand{\bp}{\mathbf p}
\newcommand{\br}{\mathbf r}

\newcommand{\Sec}[1]{Sec.~\ref{#1}}
\newcommand{\App}[1]{Appendix~\ref{#1}}
\newcommand{\Eq}[1]{Eq.~\eqref{#1}}
\newcommand{\Eqs}[1]{Eqs.~\eqref{#1}}
\newcommand{\Fig}[1]{Fig.~\ref{#1}}

\definecolor{darkgreen}{rgb}{0,0.5,0}
\definecolor{orange}{rgb}{1,0.5,.3}
\definecolor{darkred}{rgb}{.7,0,0}
\definecolor{purple}{rgb}{0.6,0,0.5}
\definecolor{darkpetrol}{RGB}{0,73,76}

\usepackage[normalem]{ulem} % to use strikethrough command \sout{}

\newcommand{\ee}{\mathrm{e}}
\newcommand{\ii}{\mathrm{i}}
\newcommand{\ket}[1]{\left| #1 \right\rangle}

\newcommand{\braket}[1]{\left\langle #1 \right\rangle}

\usepackage[compat=1.1.0]{tikz-feynman}
\usepackage[compat=1.1.0]{tikz-feynhand}
\usepackage{adjustbox}

\begin{document}

\title{From mobile to static: capturing the onset of the orthogonality catastrophe in the mass-imbalanced Fermi polaron}

\author{Emilio Ramos Rodríguez}
\affiliation{Université Paris Cité, Laboratoire Matériaux et Phénomènes Quantiques (MPQ), CNRS, F-75013, Paris, France}

\author{Giuliano Orso}
\affiliation{Université Paris Cité, Laboratoire Matériaux et Phénomènes Quantiques (MPQ), CNRS, F-75013, Paris, France}

\author{Kris Van Houcke}
\affiliation{Laboratoire de Physique de l’Ecole Normale Supérieure, ENS, Université PSL, CNRS, Sorbonne Université, Université Paris Cité, F-75005 Paris, France}

\date{\today}

\begin{abstract}
As an impurity in a Fermi sea becomes heavier, it evolves from a Fermi polaron, a well-defined quasiparticle, towards
a static impurity with vanishing quasiparticle weight, a characteristic feature of Anderson's orthogonality
catastrophe. We follow this crossover by extending the polaron determinant diagrammatic Monte Carlo algorithm (pDet)
to arbitrary impurity-to-bath mass ratios ($M/m$), in three dimensions at unitarity. This allows us to access high
orders in the diagrammatic expansion of the impurity self-energy, up to diagram order $40$, for $1\leq M/m\leq128$.
The diagrammatic series diverges for all mass ratios, with a radius of convergence that depends non-monotonically on
$M/m$. 
We interpret this in terms of two competing singularities: one from three-body scattering of the impurity with two
bath fermions, leading near mass balance, and one from particle-hole excitations near the Fermi surface, leading for
heavy impurities.
 Resumming the series with a conformal mapping, we obtain the polaron energy and quasiparticle
weight across the mass-imbalance crossover, including the mass ratios of current $^{40,41}$K-$^6$Li and
$^{133}$Cs-$^6$Li experiments. Our results follow the Chevy ansatz near mass balance and approach the mass-gap theory for
heavy impurities. A Tan-type relation for the derivative of the energy with respect to $1/M$ 
relates the maximum of the polaron energy to
the competition between short-range impurity-fermion correlations and the recoil absorbed by low-energy particle-hole excitations of the Fermi sea.
For large $M/m$, the polaron energy approaches Fumi's energy with a logarithmic correction, and the
quasiparticle weight decays as $(M/m)^{-\alpha_c}$, with $\alpha_c=0.25(1)$ in agreement with the predicted value
$\alpha_c=1/4$. Both are signatures of the orthogonality catastrophe, which pDet captures from the mobile side.
\end{abstract}

\maketitle

\section{Introduction}\label{sec:intro}

The problem of a mobile impurity immersed in a Fermi sea, commonly referred to as the Fermi polaron problem, is a
paradigmatic example of a strongly correlated quantum many-body system. While the polaron concept was originally
introduced for electrons coupled to lattice phonons in ionic crystals~\cite{Landau:1933,Landau:1948ijj,Fröhlich1954},
its fermionic counterpart has become a central object of interest in ultracold atomic
gases~\cite{Chevy2006,Combescot2007,Massignan:2014,massignan2025polarons}, where its properties can be precisely
probed and controlled~\cite{Schirotzek:2009exp,Kohstall2012,Cetina2015,Scazza2017,Yan2019,Ness:2020PolMol}. 
Despite its apparent simplicity, the Fermi polaron problem encompasses a wide range of phenomena. These include
quasiparticle formation~\cite{Prokofev:2008,Prokofev:2008_2,Vlietinck:2013,Adlong:2020,Vivanco2025}, the transition from a polaron to a molecular
state at strong attraction~\cite{Prokofev:2008,Schirotzek:2009exp,Punk:2009PolMol,Ness:2020PolMol,Pascual2025}, and metastable repulsive
polarons~\cite{Kohstall2012,Scazza2017}. 
For a static impurity, the quasiparticle picture breaks down, a phenomenon known as the Anderson
orthogonality catastrophe (OC)~\cite{Anderson:1967,Nozieres:1969,Combescot1971,Knap:2012OC,Cetina2016,Schmidt2018,Adlong:2021,Wang:2022}. For a mobile impurity in one dimension, Fermi-liquid theory fails
altogether~\cite{OrsoJan2026,OrsoSep2026}.

Recent experimental~\cite{hennebichler2026,rautenberg2026,rautenberg2026anderson} and
theoretical~\cite{Chen2025Massgap,rodriguez2026} advances have renewed interest in the crossover between mobile and
static impurities. In particular, a central question is how the quasiparticle properties evolve as the impurity
becomes heavier. 
A widely used theoretical approach relies on variational wave
functions~\cite{Chevy2006,Combescot2007,Combescot2008,Meera:2011,Parish:2016}, 
in which interactions dress the impurity through a truncated set of
particle-hole excitations of the Fermi sea. Restricting the wave function to a single particle-hole pair, referred
to as the Chevy ansatz~\cite{Chevy2006}, leads to remarkably accurate results in the mass-balanced case, which is
naturally realized in ultracold atoms when the impurity is a different hyperfine state of the same atomic species.
As the impurity becomes heavier, however, the ground state involves an increasing number of particle-hole
excitations, eventually leading to the OC, with a vanishing quasiparticle weight $Z$ in the static limit.
This behavior cannot be captured by any ansatz truncated to a finite number
of particle-hole pairs.

The mass-gap theory for Fermi polarons~\cite{Chen2025Massgap} was recently introduced to describe a heavy but mobile
impurity close to the static limit. In this theory, the recoil of the impurity, of mass $M$, opens an energy gap
$\Delta=k_F^2/M$ for particle-hole excitations near the Fermi surface, with $k_F$ the Fermi momentum of the bath,
leading to an approximate quadratic Hamiltonian. 
This approach captures the decay of the quasiparticle weight as the impurity mass increases towards the
static limit. Towards mass balance, however, its predictions become less accurate than those of other variational
and numerical methods. A controlled theoretical framework that encompasses both regimes is therefore highly
desirable.

Diagrammatic Monte Carlo (DiagMC) provides a systematic way to go beyond the Chevy
ansatz~\cite{Prokofev:2008,Prokofev:2008_2,Vlietinck:2013,Vlietinck2014diag}. DiagMC stochastically sums Feynman diagrams up
to a certain maximal order, thereby capturing contributions from many particle-hole excitations. The
mass-imbalanced Fermi polaron has previously been studied with a DiagMC method that samples the diagram topologies
stochastically~\cite{Pollet:2015}. Since the number of topologies grows factorially with the order, these simulations
were limited to orders of about 10--15, at which the series may still look convergent even if it is not. Moreover, the
polaron energy was computed mainly for light impurities, with mass ratios up to $M/m=2$, so that the evolution towards
the OC remained out of reach.

The polaron determinant DiagMC algorithm (pDet)~\cite{VanHoucke:2020} overcomes the limitation in diagram order. For
a given set of space-time coordinates of the interaction vertices, it sums all diagram topologies of a given order at
once through a determinant, which can be computed at a cost that grows only polynomially with the order.
This allows us to reach orders up to $N=40$ and gives access to the large-order behavior of the diagrammatic
series, which determines how the series can be resummed.

In this work, we extend pDet to the mass-imbalanced Fermi polaron in three dimensions at unitarity, i.e., for a
diverging $s$-wave scattering length, and follow its evolution towards the heavy-impurity limit. 
We first determine the large-order behavior of the diagrammatic series for the impurity self-energy.
We find that the series is divergent for all mass ratios, with a radius of convergence that depends non-monotonically
on the mass ratio. 
We interpret this behavior in terms of two competing singularities: one originating from the three-body diagrams,
describing the scattering of the impurity with two bath fermions in the medium, which sets the radius of convergence
near mass balance, and one that we attribute to particle-hole excitations at the Fermi surface, which sets it for
heavy impurities.
Knowing the position of the leading singularity, we resum the series by a conformal mapping and
obtain the polaron energy and quasiparticle weight across the whole range of mass ratios. Interestingly, the polaron
energy exhibits a maximum as a function of the mass ratio. We study this behavior with a Tan-type relation for its
derivative with respect to the inverse impurity mass, which reflects the interplay between short-range
impurity-fermion correlations and particle-hole excitations of the Fermi sea. For increasingly heavy impurities,
these excitations take over: the polaron energy approaches Fumi's energy~\cite{Fumi:1955} with a logarithmic
correction, and the quasiparticle weight decays as a power law with an exponent set by scattering at the Fermi
surface~\cite{Rosch:1999,Chen2025Massgap}. Both are hallmarks of the OC, which pDet thus captures from the mobile
side.

This paper is structured as follows. In Sec.~\ref{sec:model}, we introduce the Fermi-polaron model, relate the
polaron energy and quasiparticle weight to the impurity self-energy, and describe the extension of the pDet
algorithm to the mass-imbalanced case. In Sec.~\ref{sec:resum}, we analyze the convergence properties of the
diagrammatic series as a function of the mass ratio. We show that its radius of convergence depends
non-monotonically on $M/m$ (Sec.~\ref{sec:radius}) and interpret this behavior in terms of two competing
singularities (Sec.~\ref{sec:singularities}). We then present the conformal mapping used to resum the series and the
extrapolation to infinite order (Sec.~\ref{sec:conformal}). 
In Sec.~\ref{sec:results}, we present our results for the polaron energy (Sec.~\ref{sec:energy}) and the
quasiparticle weight (Sec.~\ref{sec:Z}), comparing them with the Chevy ansatz and the mass-gap description. In
Sec.~\ref{sec:exp}, we give results for the mass ratios realized in current $^{40,41}$K-$^6$Li and $^{133}$Cs-$^6$Li
experiments. We conclude in Sec.~\ref{sec:conclusion}.

\section{Model and Method}\label{sec:model}

We consider a single impurity of mass $M$ immersed in a bath of fermions with mass $m$, with a contact
impurity-fermion interaction of bare coupling $g$.
The Hamiltonian in three dimensions is given by (in units $\hbar=1$)
\begin{align}\label{eq:ham}
\hat{H}=&\sum_{\bk}\frac{\bk^2}{2m}\hat{c}^\dagger_{\bk}\hat{c}_{\bk}+\sum_{\bk}\frac{\bk^2}{2M}\hat{d}^\dagger_{\bk}\hat{d}_{\bk}\nonumber\\
&+\frac{g}{\mathcal{V}}\sum_{\bk,\bk',\bq}\hat{c}^\dagger_{\bk-\bq}\hat{d}^\dagger_{\bk'+\bq}\hat{d}_{\bk'}\hat{c}_{\bk}\, ,
\end{align}
where $\hat{c}_{\bk}$ ($\hat{d}_{\bk}$) annihilates a bath fermion (the impurity) with momentum $\bk$. 
Here $\mathcal{V}$ is the quantization volume, with $\frac{1}{\mathcal{V}}\sum_{\bk}\to\int\frac{d^3\bk}{(2\pi)^3}$
in the thermodynamic limit.
The momentum of each particle is restricted by an ultraviolet (UV) cutoff $|k_i|<\Lambda$ ($i=x,y,z$).
The bare coupling is fixed by requiring that the two-body problem in vacuum, at zero total momentum, reproduces the
$s$-wave scattering length $a$,
\begin{equation}\label{eq:coupling}
    \frac{1}{g}=\frac{m_r}{2\pi a}-2m_r\int_{|k_i|<\Lambda}\frac{d^3\bk}{(2\pi)^3}\,\frac{1}{\bk^2}\ ,
\end{equation}
where $m_r=mM/(m+M)$ is the reduced mass. 
We work in the zero-range limit ${\Lambda\to\infty}$ at fixed $a$, in which ${g\to0^-}$, since the integral in
\Eq{eq:coupling} diverges linearly with $\Lambda$.
We restrict our analysis to zero total momentum of the polaron and 
express all quantities in units of the Fermi energy $\epsilon_F$ and the Fermi momentum
$k_F=\sqrt{2m\epsilon_F}$ of the bath. All numerical results are obtained at unitarity, $1/(k_Fa)=0$.

We describe the impurity through its zero-momentum Green's function. In the diagrammatic expansion, we shift the
impurity dispersion by an auxiliary energy $\mu$, ${\bk^2/2M\to\bk^2/2M-\mu}$, which enters like a chemical potential
and can be chosen freely  [see \Eq{eq:mushift}]. The free impurity propagator at zero momentum is then
$G^0_\downarrow(\Omega)=1/(\ii\Omega+\mu)$, and the Dyson equation gives
$G_\downarrow(\Omega)^{-1}=\ii\Omega+\mu-\Sigma(\Omega)$, with
\begin{equation}
  \Sigma(\Omega) = \int_0^{\infty} d\tau\, \Sigma(\tau)\, \ee^{\ii\Omega\tau}
  \label{eq:SigmaOmega}
\end{equation}
the zero-momentum self-energy and $\Sigma(\tau)$ its imaginary-time counterpart. The polaron energy
$E_{\mathrm{pol}}$ and quasiparticle weight $Z_{\mathrm{pol}}$ follow from the pole of $G_\downarrow$ after the
analytic continuation ${\ii\Omega\to E_{\mathrm{pol}}-\mu}$~\cite{Combescot2007,Prokofev:2008_2,Vlietinck:2013}:
\begin{subequations}
\begin{align}
    E_{\mathrm{pol}}&=\int_0^{\infty} d\tau\, \Sigma(\tau)\ee^{(E_{\mathrm{pol}}-\mu)\tau}\,\label{eq:Epol} ,\\
     Z_{\mathrm{pol}}&=\left[1-\int_0^{\infty} d\tau\,\tau \Sigma(\tau)\ee^{(E_{\mathrm{pol}}-\mu)\tau}\right]^{-1}\label{eq:Zpol}\ ,
\end{align}
\end{subequations}
where the first equation is solved self-consistently for $E_{\mathrm{pol}}$.

%Through the pole structure of the interacting impurity Green's function, the polaron energy $E_{\mathrm{pol}}$ and quasiparticle weight $Z_{\mathrm{pol}}$ can be expressed, through the Dyson equation, in terms of
%the impurity self-energy $\Sigma(\tau)$ in imaginary time~\cite{Combescot2007,Prokofev:2008_2,Vlietinck:2013}:
%\begin{subequations}
%\begin{align}
%    E_{\mathrm{pol}}&=\int_0^{\infty} d\tau\, \Sigma(\tau;\mu)\ee^{(E_{\mathrm{pol}}-\mu)\tau}\,\label{eq:Epol} ,\\
%     Z_{\mathrm{pol}}&=\left[1-\int_0^{\infty} d\tau\,\tau \Sigma(\tau;\mu)\ee^{(E_{\mathrm{pol}}-\mu)\tau}\right]^{-1}\label{eq:Zpol}\ ,
%\end{align}
%\end{subequations}
%where the first equation is solved self-consistently for $E_{\mathrm{pol}}$. Here, $\mu$ is an auxiliary energy shift
%of the impurity dispersion, 
%which enters like a chemical potential and can be chosen freely [see \Eq{eq:mushift}].

The quasiparticle properties are thus determined by the self-energy, which is given by the sum of all 
one-particle-irreducible diagrams. 
We build the diagrams from the free propagators of the impurity, $G^0_\downarrow$, and of the bath fermions,
$G^0_{\uparrow}$.
Since the bare coupling vanishes in the zero-range limit, while the propagation of the impurity-fermion pair between
two interactions diverges linearly with $\Lambda$, the individual terms of the bare perturbation series in powers of
$g$ are ill-defined, and the interaction must instead be resummed to all orders in the ladder diagrams, which defines
the dressed vertex $\Gamma^0$:
\begin{gather}
\begin{tikzpicture}[baseline={([yshift=-0.5ex]current bounding box.center)}]
\begin{feynhand}
\vertex(b) at (-0.6,0);
\vertex(c) at (0.6,0);
\vertex (b2) at (-0.6,0.6);
\vertex (c2) at (0.6,0.6);
\graph{(b)--[edge label = {$\Gamma^{0}$}](c),(b)--(b2),(b2)--(c2),(c2)--(c)};
\end{feynhand}
\end{tikzpicture}\ =\
\begin{tikzpicture}[baseline={([yshift=-2ex]current bounding box.center)}]
\begin{feynhand}
\vertex[dot][label=$g$] (b1) at (0,0){};
\end{feynhand}
\end{tikzpicture}\ + \ \begin{tikzpicture}[baseline={([yshift=-0.2ex]current bounding box.center)}]
\begin{feynhand}
\vertex[dot] (b1) at (-1.8,0.3){};
\vertex(b) at (-0.6,0);
\vertex(c) at (0.6,0);
\vertex (b2) at (-0.6,0.6);
\vertex (c2) at (0.6,0.6);
\graph{
  (b)--[edge label = {$\Gamma^{0}$}](c),
  (b)--(b2),
  (b2)--(c2),
  (c2)--(c),
  (b1)--[fer,in=180, out=45,edge label = {$m$}](b2)
};
{\setlength{\feynhandlinesize}{1.2pt}
\setlength{\feynhandarrowsize}{5pt}
\graph{
  (b1)--[fer,in=180, out=-45,edge label' = {$M$}](b)
};
}
\end{feynhand}
\end{tikzpicture}\, ,
\end{gather}
where the lower and upper connecting lines represent the free propagators of the impurity ($M$) and of the bath
fermions ($m$), respectively, and the dots represent the bare interaction $g$. 
With $g$ given by \Eq{eq:coupling}, the divergences cancel in the ladder sum, and $\Gamma^0$ has a finite limit for
$\Lambda\to\infty$, determined by the scattering length $a$, the masses, $k_F$ and $\mu$.
All diagrams are built from $G^0_\downarrow$, $G^0_\uparrow$ and $\Gamma^0$; see \App{ap:buildingprop} for their
explicit expressions. We define the order $N$ of a diagram as the number of dressed vertices $\Gamma^0$ it contains,
so that $\Sigma(\tau)=\sum_N\Sigma_N(\tau)$, with $\Sigma_N(\tau)$ the sum of all the diagrams of order $N$.

\begin{figure}[t]
	\centering
	\includegraphics[width=0.47\textwidth]{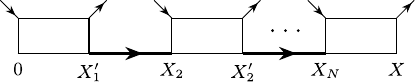}
\caption{Backbone of the $N$th-order self-energy diagram [\Eq{eq:backbone}]: $N$ dressed vertices $\Gamma^0$ connected
by impurity propagators $G^0_\downarrow$, with $X_i=(\tau_i,\br_i)$ and $X_i'$ the space-time coordinates of the two
ends of the $i$th vertex. The open ends are connected by bath propagators $G^0_\uparrow$.}
	\label{fig:backbone}
\end{figure}

The Chevy ansatz~\cite{Chevy2006} corresponds to a single insertion of the dressed vertex in the self-energy,
${\Sigma_1(\br,\tau)=\Gamma^0(\br,\tau)G^0_\uparrow(\br,-\tau)}$, and its energy follows from inserting
${\Sigma_1(\tau)=\int d^3\br\,\Sigma_1(\br,\tau)}$ into \Eq{eq:Epol}.
To include higher orders, we use the pDet algorithm~\cite{VanHoucke:2020}, which samples the diagrams in position space and imaginary time.
The $N$th-order diagrams consist of a backbone of $N$ dressed vertices connected by impurity propagators
[see \Fig{fig:backbone}], and bath propagators that connect the vertices of the backbone in all possible ways, except for
those that would form a ladder between consecutive vertices, which are already included in $\Gamma^0$.
For a given space-time configuration of the vertices, the sum over all these connections, i.e., over
all topologies, is given by a single determinant, which can be computed at a cost that grows only polynomially with the order.
Reducible
contributions are removed recursively, and the vertex positions and imaginary times are sampled stochastically. 
The algorithm is the same as for equal masses~\cite{VanHoucke:2020}: the impurity mass enters only through $G^0_\downarrow$ and $\Gamma^0$.
Further details on the diagrams and their evaluation through determinants are given in \App{ap:buildingdet}.

For each mass ratio, we sample the self-energy with 64 independent Markov chains, and all
statistical errors are obtained with the jackknife method (see \App{ap:stat}). The self-energy is computed for
$0<\tau<\tau_{\max}$, where the maximal imaginary time $\tau_{\max}$ is chosen large enough that the integrands in
\Eqs{eq:Epol} and \eqref{eq:Zpol} have decayed for all orders considered. As the mass ratio increases, we increase
$\tau_{\max}$ from $80/\epsilon_F$ to $300/\epsilon_F$, and the highest order from $N_{\max}=30$, for $M/m\le 32$, to
$N_{\max}=40$, for $M/m\ge 50$.

Since $\mu$ enters only through the impurity, which propagates from imaginary time $0$ to $\tau$ in every
self-energy diagram, a change of $\mu$ only multiplies the self-energy by an exponential. Making the dependence on
$\mu$ explicit, we have
\begin{equation}
  \Sigma(\tau;\mu') = \ee^{(\mu'-\mu)\tau}\,\Sigma(\tau;\mu) ,
  \label{eq:mushift}
\end{equation}
and the same holds for each order $\Sigma_N(\tau;\mu)$. Consequently, $\Sigma(\Omega;\mu)$ depends on $\Omega$ and
$\mu$ only through ${\ii\Omega+\mu}$, and \Eq{eq:Epol} can be written as
${E_{\mathrm{pol}}=\Sigma(\Omega=0;\mu=E_{\mathrm{pol}})}$. 
In the following, we therefore set $\mu=E_{\mathrm{pol}}$ and write $\Sigma_N(\tau)\equiv\Sigma_N(\tau;\mu=E_{\mathrm{pol}})$
and $\Sigma_N(\Omega=0)\equiv\Sigma_N(\Omega=0;\mu=E_{\mathrm{pol}})=\int d\tau\,\Sigma_N(\tau)$, which do not depend on
the value of $\mu$ used in the simulation.

%Since $\mu$ enters only through the impurity, which propagates from imaginary time $0$ to $\tau$ in every
%self-energy diagram, a change of $\mu$ only multiplies the self-energy by an exponential. Making the dependence on
%$\mu$ explicit, we have
%\begin{equation}
%  \Sigma(\tau;\mu') = \ee^{(\mu'-\mu)\tau}\,\Sigma(\tau;\mu) ,
%  \label{eq:mushift}
%\end{equation}
%and the same holds for each order $\Sigma_N(\tau;\mu)$. Defining the zero-momentum self-energy at frequency $\Omega$,
%\begin{equation}
%  \Sigma(\Omega;\mu) = \int_0^{\infty} d\tau\, \Sigma(\tau;\mu)\, \ee^{\ii\Omega\tau} ,
%  \label{eq:SigmaOmega}
%\end{equation}
%which depends on $\Omega$ and $\mu$ only through ${\ii\Omega+\mu}$, \Eq{eq:Epol} corresponds to the analytic
%continuation ${\ii\Omega\to E_{\mathrm{pol}}-\mu}$, or equivalently, ${E_{\mathrm{pol}} = \Sigma(\Omega=0;\mu=E_{\mathrm{pol}})}$.
%In the following, we therefore characterize the contributions of the different orders by
%${\Sigma_N(\tau;\mu=E_{\mathrm{pol}})}$ and ${\Sigma_N(\Omega=0;\mu=E_{\mathrm{pol}})}$, which do not depend on the value of
%$\mu$ used in the simulation.

\section{Large-order behavior and resummation}\label{sec:resum}

\begin{figure}[t]
	\centering
	\includegraphics[width=0.48\textwidth]{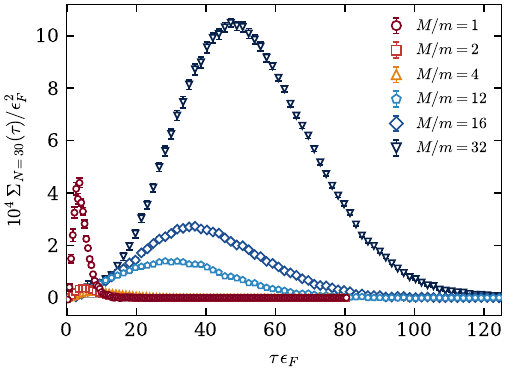}
	\caption{Imaginary-time self-energy contribution $\Sigma_N(\tau)$ at order $N=30$ for increasing values of the mass
ratio, evaluated at $\mu=E_{\rm pol}$ for each mass ratio, so that the area under each curve is
$\Sigma_{30}(\Omega=0)$. Error bars are statistical errors.}
	\label{fig:sigma_tau}
\end{figure}

\begin{figure}[t]
	\centering
	\includegraphics[width=0.48\textwidth]{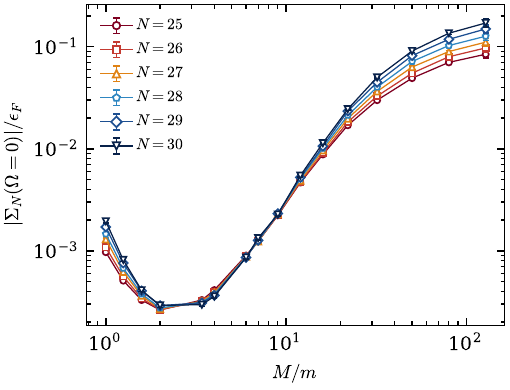}
	\caption{Absolute value of the zero-frequency contributions $\Sigma_N(\Omega=0)=\int d\tau\,\Sigma_N(\tau)$ as a
function of the mass ratio for distinct high-order contributions. Statistical error bars are smaller than the
symbols.}
	\label{fig:sigma_freq_M}
\end{figure}

As in the mass-balanced case~\cite{VanHoucke:2020}, the convergence properties of the diagrammatic series for the
self-energy are determined by its high-order contributions. 
Their behavior depends strongly on the mass ratio, as illustrated for $N=30$ in \Fig{fig:sigma_tau}: beyond
$M/m\approx4$, $\Sigma_{30}(\tau)$ grows in magnitude and extends over a broader range of imaginary times. The weight
of the high orders is quantified by the zero-frequency contributions $\Sigma_N(\Omega=0)$, i.e., the $N$th-order
contributions to the right-hand side of \Eq{eq:Epol}, shown in \Fig{fig:sigma_freq_M}.
The
high-order contributions are smallest around ${M/m\approx 2\,\text{--}\,4}$ and grow by almost three orders of magnitude towards
large mass ratios. Around the minimum, they even decrease slightly with $N$ over the range of orders that we show. 
As shown in \Sec{sec:radius}, this decrease comes from a power-law prefactor in the asymptotic behavior, and the
series is nevertheless divergent.

\subsection{Radius of convergence}\label{sec:radius}

We introduce the generating function ${\Sigma(z)=\sum_{N}\Sigma_N\,z^{N-1}}$, whose value at $z=1$ is the
physical self-energy.
For a fixed mass ratio, we find that the high-order contributions $\Sigma_N(\Omega=0)$ are well described by the
asymptotic form
\begin{align}
  \Sigma_N(\Omega=0) \underset{N\to\infty}{\simeq}\,
  &N^{-3/2}\Big[ C_1\,(-1)^N R^{-N}\left(1+\frac{b_1}{N}\right)\nonumber\\
  &+ C_2\, R'^{-N} \Big],
\label{eq:assympt}
\end{align}
with $R<R'$. The prefactor $N^{-3/2}$ corresponds to a square-root branch point and is consistent with our data,
although fits with a free exponent $N^{-\gamma}$ give rather large error bars on $\gamma$. The coefficient $b_1$
accounts for the leading correction to this behavior.

We extract $R$ in two ways: by fitting the leading term of \Eq{eq:assympt} with $b_1=0$ to the orders
$15\le N\le N_{\max}$, which gives the $R$ used in the conformal mapping of \Sec{sec:conformal}, and by fitting the
full form to $8\le N\le N_{\max}$. The two agree to within $0.7\%$.
In Ref.~\cite{VanHoucke:2020}, for equal masses, a pure exponential fit, $(-1)^NR^{-N}$, gave an excellent description of
the orders $24\le N\le 30$, including a collapse of their imaginary-time dependence, with $R=0.878(2)$. 
Over such a narrow range of orders, the power-law prefactor can be absorbed into a slightly larger effective radius.
Indeed, fitting a pure exponential to our data for $N\ge 20$ gives $R=0.877(2)$ at $M/m=1$.

\begin{figure}[t]
	\centering
	\includegraphics[width=0.48\textwidth]{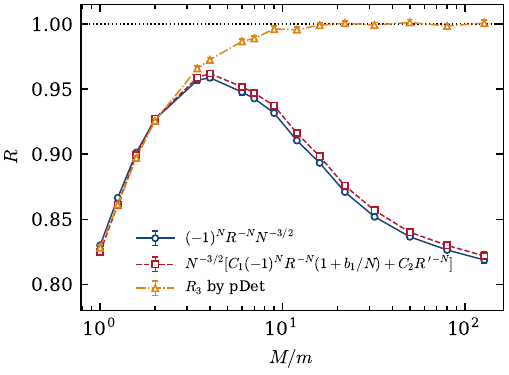}
		\caption{Convergence radius, $R$, of the diagrammatic series of the self-energy as a function of the mass ratio.
	Circles: fit of the leading term of \Eq{eq:assympt}, with $b_1=0$, to the orders $N\ge 15$. Squares: fit of
\Eq{eq:assympt} to $N\ge 8$.
	Triangles: radius of convergence $R_3$ of the three-body diagrams of \Fig{fig:three_body}(b), obtained with pDet restricted
to these diagrams (see also \Fig{fig:R3_pdet}).
	The dotted line marks $R=1$.}
	\label{fig:R_map}
\end{figure}

As shown in \Fig{fig:R_map}, the radius of convergence depends non-monotonically on the mass ratio.
Starting from $R\simeq 0.83$ at $M/m=1$, it increases up to $R\simeq 0.96$ around $M/m\approx 4$, and then decreases
again towards $R\simeq 0.82$ at $M/m=128$. The series is divergent for all mass ratios, but it comes closest to
convergence at intermediate mass ratios, where the high-order contributions are smallest [cf. \Fig{fig:sigma_freq_M}].

\begin{figure}[t]
  \centering
  \includegraphics[width=\columnwidth]{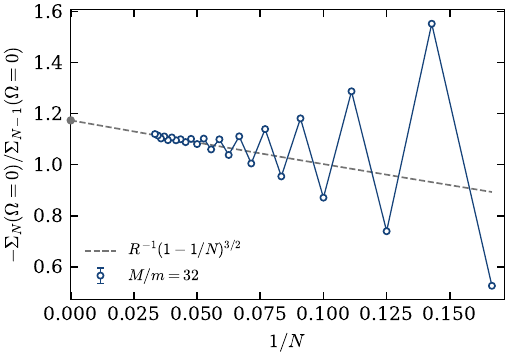}
  \caption{Ratio of successive orders, $-\Sigma_N(\Omega=0)/\Sigma_{N-1}(\Omega=0)$, as a function of $1/N$ for
$M/m=32$. The thin line connects the data points. 
Dashed line: behavior for a single singularity at $z=-R$, $R^{-1}(1-1/N)^{3/2}$, with $R$ from the single-term fit of
\Fig{fig:R_map}.
The gray circle marks $1/R$. The even-odd oscillation around
this line stems from the singularity at $z=R'$ on the positive real axis.}
  \label{fig:ratio}
\end{figure}

An additional singularity, at $z=R'$, is visible in the ratios of successive orders, shown in \Fig{fig:ratio} for
$M/m=32$. For a single singularity at $z=-R$, these ratios would approach $1/R$ smoothly, linearly in $1/N$
[dashed line]. The singularity at $z=R'$ on the positive real axis adds a correction of relative order
$(-1)^N(R/R')^N$ to the leading term, so that the ratios oscillate between even and odd $N$, with an amplitude that
decreases as $(R/R')^N$. A second singularity on the negative real axis would instead only give a smooth correction,
and a pair of complex-conjugate singularities would give an oscillation with a period different from two. The
even-odd modulation in \Fig{fig:ratio} is clearly visible up to $N\approx 25$, and we find $R'\approx 1.05$--$1.25$. 
A singularity on the positive real axis, outside the unit circle, was also found at equal masses in
Ref.~\cite{VanHoucke:2020}, from the tail of the conformally mapped series. 
A singularity on the positive real axis of an expansion in the coupling constant can signal a phase transition.
Here, however, $z$ is a formal parameter of the generating function $\Sigma(z)$, not the physical coupling, so that
$R'$ cannot be directly identified with a transition point. Since $R'>1$, the singularity lies beyond the
physical point $z=1$ and does not prevent the conformally mapped series from converging there.

\subsection{Competing singularities}\label{sec:singularities}

\begin{figure}[t]
	\centering
\includegraphics[width=0.48\textwidth]{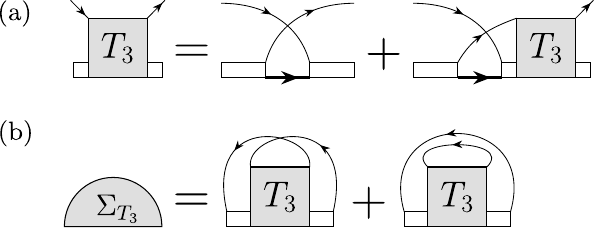}
	\caption{(a) Three-body $T$-matrix ($T_3$), generated by repeated exchange of a fermion between the impurity-fermion
pair (open boxes, $\Gamma^0$) and a second fermion. (b) Self-energy diagrams obtained by closing $T_3$ with two hole
lines in the two possible ways. These diagrams determine $R_3$.}
	\label{fig:three_body}
\end{figure}

At mass balance and unitarity, the divergence of the self-energy series was previously found to be controlled by
three-body diagrams, in which the impurity scatters repeatedly between two fermions of the Fermi sea
[\Fig{fig:three_body}]~\cite{VanHoucke:2020}.
To determine their radius of convergence $R_3$ as a function of the mass ratio, we restrict the pDet sampling to
these diagrams, shown as open triangles in \Fig{fig:R_map}.
Their high orders alternate in sign and are well described by the prefactor $N^{-3/2}$ of \Eq{eq:assympt}, which
supports the exponent $\gamma=3/2$ used for the full series.
$R_3$ can also be
obtained analytically from the known eigenvalues of the scale-invariant Skorniakov--Ter-Martirosian (STM)
kernel~\cite{STM1957,Efimov1973,Helfrich2010} of the three-body problem, in agreement with the pDet values; see \App{ap:R3}.

At mass balance, $R_3=0.828(2)$, in agreement with the exact value $3\sqrt{3}/(2\pi)\simeq0.827$ [\Eq{eq:R3}] and with
$R=0.825(2)$ from the full fit of \Eq{eq:assympt}, confirming that the leading singularity originates from the
three-body diagrams.
As the mass ratio increases, $R_3$ grows together with the full $R$ up to $M/m\approx2$.
For heavier impurities, however, $R_3$ keeps increasing towards one, whereas $R$ reaches its maximum around
$M/m\approx4$ and decreases again. The three-body diagrams therefore cannot account for the decrease of $R$ at large
mass ratios.

We interpret this behavior in terms of two competing singularities of $\Sigma(z)$. Since the high orders alternate
in sign for all mass ratios, the leading singularity remains on the negative real axis.
In the limit
of an infinitely heavy impurity, the problem reduces to non-interacting fermions in a static potential, and the
exchange of fermions mediated by the impurity is suppressed. 
The weight of the three-body diagrams is therefore expected to decrease as the impurity becomes heavier, consistent
with the three-body singularity, at $z=-R_3$, moving away from the origin, towards $z=-1$ [\Fig{fig:R_map}].
At the same time, the reduced recoil energy of the impurity enhances particle-hole excitations near the Fermi surface.
A natural explanation for the decrease of $R$ at large mass ratios is a second singularity, at $z=-R_F$, related to the
infrared divergence underlying the orthogonality catastrophe, which moves closer to the origin as the mass ratio
increases.
In this picture, the maximum of $R$ marks the crossing between these two singularities, such that
$R\simeq\min(R_3,R_F)$. Both are distinct from the singularity at $z=R'$ on the positive real axis, which does not
limit the convergence.

\begin{figure}[t]
  \centering
  \includegraphics[width=\columnwidth]{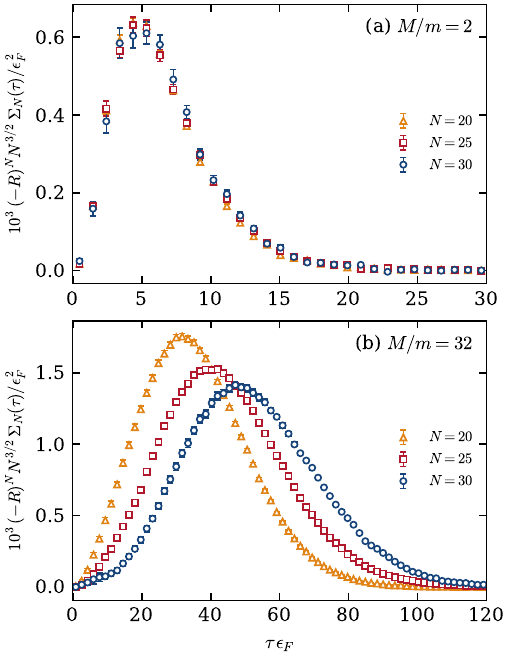}
  \caption{High-order contributions $\Sigma_N(\tau)$, scaled by $(-R)^NN^{3/2}$, as a
  function of imaginary time for $N=20$, $25$ and $30$. (a) For $M/m=2$, the data
  collapse onto a single curve, as expected if \Eq{eq:assympt} holds uniformly in $\tau$. (b) For $M/m=32$, there is no collapse: the weight
  moves to longer times with increasing $N$. $R$ is taken from the single-term fit of \Fig{fig:R_map}.}
  \label{fig:overlap}
\end{figure}

We expect $R_F$ to emerge from the buildup of many low-energy particle-hole excitations near the Fermi surface, which
a priori involves many classes of diagrams, and we have not identified a specific class responsible for it.
This picture is, however, consistent with the observed imaginary-time dependence of the high orders. Low-energy
particle-hole excitations correspond to long imaginary times, so that a divergence driven by them should shift the
weight of the high orders to increasingly long times. The high orders of the three-body diagrams, in contrast, are
dominated by momenta much larger than $k_F$, and their weight remains at relatively short times as $N$ increases.
If \Eq{eq:assympt} holds uniformly in $\tau$, the rescaled curves $(-R)^NN^{3/2}\Sigma_N(\tau)$ for different high
orders collapse onto a single curve. This is the case for $M/m=2$ [\Fig{fig:overlap}(a)], as for equal masses in
Ref.~\cite{VanHoucke:2020}, with the weight at relatively short times. However, for $M/m=32$ [\Fig{fig:overlap}(b)], there is no
collapse: with increasing order, the weight moves to longer times. 
The collapse starts to break down around the maximum of $R$, where the singularities cross.

\subsection{Resummation by conformal mapping}\label{sec:conformal}

\begin{figure}[t]
	\centering
	\includegraphics[width=0.48\textwidth]{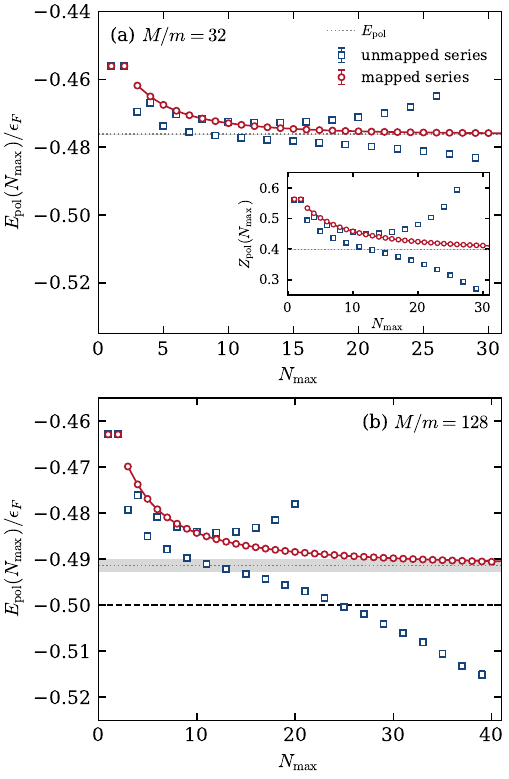}
	\caption{Polaron energy computed for a maximum diagram order $N_{\max}$ for the unmapped series [blue squares] and
	the mapped series [red circles], for (a) $M/m=32$ and (b) $M/m=128$. We fit the mapped series with \Eq{eq:fit}
	[red line]. The gray dotted line and band show the extrapolated value $E_{\rm pol}$ and its error, and the dashed
	line in (b) the static limit $-\epsilon_F/2$. 
	Unmapped results are not shown for even orders where the truncated pole equation has no solution.
	 Inset: quasiparticle weight at the extrapolated energy $E_{\rm pol}$,
	for the unmapped series [blue squares] and the mapped series [red circles], with its fitting function [red line].}
	\label{fig:Epol_map}
\end{figure}

Since $R<1$ for all mass ratios, the physical point $z=1$ lies outside the disk of convergence, and the partial sums
of the series do not converge.
We therefore perform a conformal transformation~\cite{VanHoucke:2020},
\begin{equation}\label{eq:conformal}
    z(w)=\frac{Aw}{(1-w)^\alpha}\,,\qquad A=2^\alpha R\,,
\end{equation}
which maps the singularity at $z=-R$ to $w=-1$, while the physical point is mapped to ${w_1:=w(z=1)<1}$. The
re-expanded series in $w$ converges at $w_1$. Here, $\alpha$ is a free parameter that controls the convergence
properties of the transformation but does not affect the converged value. 
We use $\alpha=1$ and check the dependence on $\alpha$, as detailed in \App{ap:extrap}.

In \Fig{fig:Epol_map}, we show the polaron energy as a function of the maximum diagram order $N_{\max}$, obtained by
solving \Eq{eq:Epol} with the self-energy truncated at order $N_{\max}$, for $M/m=32$ and $M/m=128$. Without
conformal mapping [blue squares], the results oscillate between even and odd orders with a growing amplitude,
reflecting the divergence of the series. 
%For $N_{\max}\gtrsim 20$, the truncated pole equation at even orders has no solution in the range where the integral
%in \Eq{eq:Epol} converges.
For $N_{\max}\gtrsim 20$ and $M/m=128$, the truncated pole equation at even orders has no solution.
After the conformal mapping [red circles], the results converge smoothly, and we extrapolate
them to infinite order with the fit function
\begin{equation}\label{eq:fit}
    f(N)=E_{\mathrm{pol}}+c_0\ee^{-c_1N}N^{-c_2}\left(1+\frac{c_3}{N}+\frac{c_4}{N^2}\right)\,,
\end{equation}
with $\{E_{\mathrm{pol}},\,c_i\}$ the fitting parameters, such that ${f(N\to\infty)=E_{\mathrm{pol}}}$; more details about the fitting procedure are given in \App{ap:extrap}. At $M/m=32$, the mapped result at $N_{\max}=30$ differs from the extrapolated value by only
$2.7\times 10^{-4}\epsilon_F$. At $M/m=128$, the convergence is slower, and the difference at $N_{\max}=40$ is
$8\times 10^{-4}\epsilon_F$, comparable to the error of the extrapolation.

Once we obtain the polaron energy, we compute the quasiparticle weight, \Eq{eq:Zpol}, with all orders evaluated at
the same energy $E_{\rm pol}$, and extrapolate it with the same fit function [inset of \Fig{fig:Epol_map}(a)]. 
The quasiparticle weight converges more slowly than the energy: at $M/m=32$, $Z_{\rm pol}(N_{\max}=30)$ still lies
$3\%$ above the extrapolated value.
 This is expected, since $Z_{\rm pol}$ involves the derivative of the self-energy
with respect to the energy, which enhances the high orders. 

\section{Quasiparticle Properties}\label{sec:results}

\subsection{Polaron energy}\label{sec:energy}

\begin{figure}[t]
	\centering
	\includegraphics[width=0.48\textwidth]{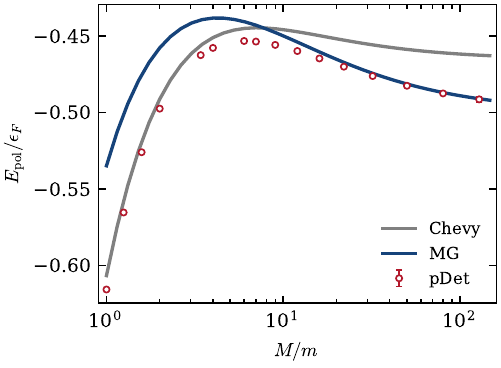}
	\caption{Polaron energy $E_\mathrm{pol}$ as a function of the mass ratio for the pDet algorithm [red circles],
	Chevy ansatz [gray line] and mass-gap description [blue line]. Error bars (statistical, and dependence on the
	conformal-map parameter $\alpha$ and on the range of orders used in the extrapolation) are smaller than the
	symbols. } 
	\label{fig:Epol}
\end{figure}

In \Fig{fig:Epol}, we show our final extrapolated results for the polaron energy and compare them with the Chevy
variational ansatz [gray line] and the mass-gap description (MG) [blue line]. 
At unitarity,
$E_{\mathrm{pol}}$ exhibits a non-monotonic dependence on the mass ratio, displaying a maximum for all three methods.
Our pDet results follow the Chevy ansatz near mass balance and approach the MG towards the static limit.
% , thus capturing the full crossover into the heavy-impurity regime.

The origin of this maximum becomes apparent by applying the Hellmann--Feynman theorem with respect to $1/M$ to
$E_{\mathrm{pol}}$ [\App{ap:tan}]. This yields the Tan-type relation
\begin{equation}\label{eq:tan_M}
    \frac{\mathrm{d}E_{\mathrm{pol}}}{\mathrm{d}(1/M)}=\frac{1}{2}\langle\hat{P}_I^2\rangle_C+\frac{C}{8\pi a}\,,
\end{equation}
where
\begin{equation}
    \langle\hat{P}_I^2\rangle_C:=\frac{1}{\mathcal{V}}\sum_{\bk}\bk^2\left[n_I(\bk)-\frac{C}{\bk^4}\right]
\end{equation}
is the second moment of the impurity momentum distribution
${n_I(\bk)=\mathcal{V}\langle\hat{d}^\dagger_{\bk}\hat{d}_{\bk}\rangle}$, normalized as
${\frac{1}{\mathcal{V}}\sum_{\bk}n_I(\bk)=1}$ and regularized by subtracting its large-momentum tail $C/\bk^4$, where
${C=\lim_{\bk\to\infty}\bk^4n_I(\bk)}$ is the contact~\cite{TAN20082971}. 
The UV divergences of the kinetic and interaction energies cancel exactly, so that the derivative is expressed in
terms of two finite observables, $\langle\hat{P}_I^2\rangle_C$ and $C$.
Analogously to Tan's adiabatic relation~\cite{TAN20082952,Werner2012,Werner2024}, \Eq{eq:tan_M} holds for exact eigenstates, for the Chevy ansatz (whose variational space does not depend on $M$), and for the ground state of the MG Hamiltonian, and thus applies to all three curves in \Fig{fig:Epol}. In the case of the MG, the momentum distribution of
the impurity is replaced by the momentum distribution of the bath [\App{ap:MG}].

\begin{figure}[t]
	\centering
	\includegraphics[width=0.48\textwidth]{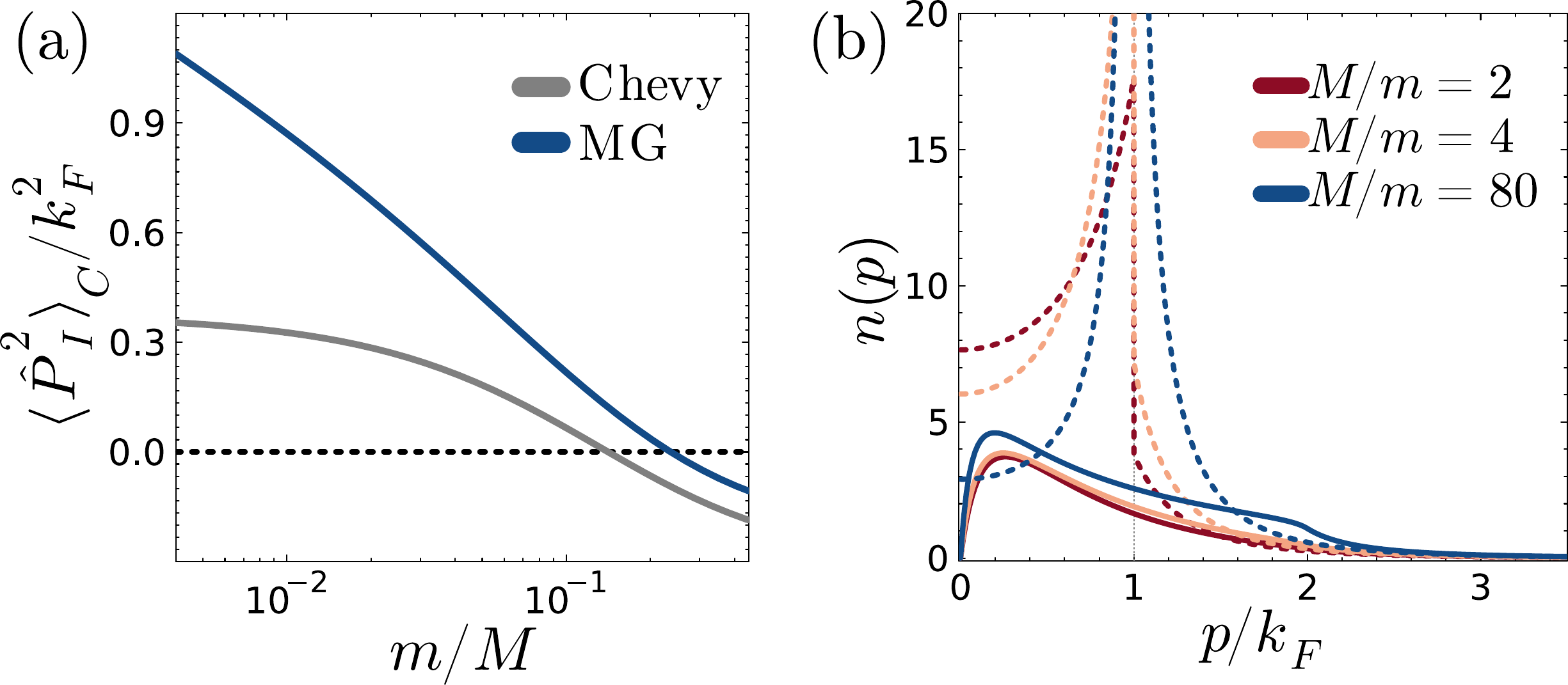}
	\caption{(a) Regularized second moment of the impurity momentum, $\langle\hat{P}_I^2\rangle_C$, as a function of the inverse
mass ratio. Towards the static
	limit, $m/M=0$, MG follows \Eq{eq:P2_log} and diverges, whereas the Chevy ansatz gives a finite value.
	(b) Momentum distribution of the impurity, $n_I(\bp)$, in the Chevy ansatz [solid lines], with weight restricted
	mostly to $0<p<2k_F$, and bath excitation distribution of MG, $n_{\mathrm{MG}}(\bp)$ [dotted lines], describing the
	accumulation of excitations near the Fermi momentum.}
	\label{fig:np}
\end{figure}

Equation~\eqref{eq:tan_M} attributes the non-monotonicity to the weight of $n_I$ relative to its contact tail. At
unitarity, the contact term in \Eq{eq:tan_M} vanishes, so that the maximum of $E_{\rm pol}$ is located where
$\langle\hat{P}_I^2\rangle_C=0$.
Since we work at zero total momentum, $\langle\hat{P}_I^2\rangle$ equals the squared momentum transferred to the Fermi
sea by the dressing cloud. Its UV-divergent part stems from the short-distance impurity-fermion correlations encoded
in $C$, and $\langle\hat{P}_I^2\rangle_C$ is what remains after subtracting this universal tail. As a regularized
quantity, it can be negative.
%
%
%Since we work at zero total momentum,
%$\langle\hat{P}_I^2\rangle_C$ directly measures the momentum transferred to the Fermi sea by the dressing cloud,
%beyond the short-distance impurity--fermion correlations encoded in $C$. 
As the impurity becomes heavier, the recoil cost of
particle-hole excitations ($\sim k_F^2/M$) decreases, and $\langle\hat{P}_I^2\rangle_C$ increases
[\Fig{fig:np}(a)]. The two approximate descriptions differ qualitatively in this respect, as seen in \Fig{fig:np}(b). In the
Chevy ansatz, the impurity momentum is the momentum transferred by a single particle-hole pair, ${\bp=\bq-\bk}$ with
${q<k_F<k}$, so that the weight is restricted mostly to ${0<p<2k_F}$, 
and $\langle\hat{P}_I^2\rangle_C$ saturates to a finite value [\App{ap:chevy}].
In MG, the bath excitation distribution is
\begin{equation}\label{eq:np_MG}
n_{\text{MG}}(\bp)=\mathcal{V}\Theta(p-k_F)\tilde{n}_F(\bp)+\mathcal{V}\Theta(k_F-p)\left[1-\tilde{n}_F(\bp)\right]\, ,
\end{equation}
where $\tilde{n}_F(\bp)=\langle\widetilde{\text{FS}}|\hat{c}^\dagger_{\bp}\hat{c}_{\bp}|\widetilde{\text{FS}}\rangle$
is the momentum distribution in the ground state $|\widetilde{\text{FS}}\rangle$ of the MG quadratic
Hamiltonian~\cite{Chen2025Massgap}. 
It is discontinuous at $p=k_F$, where it develops a peak whose height grows with $M/m$,
signaling the accumulation of particle-hole pairs near the Fermi momentum as the mass gap $\Delta=k_F^2/M$ closes. 
Since MG includes arbitrarily many particle-hole pairs, the derivative grows logarithmically,
\begin{equation}\label{eq:P2_log}
\frac{\mathrm{d}E^{(\mathrm{MG})}_{\mathrm{pol}}}{\mathrm{d}(1/M)}\stackrel{M\to\infty}{\sim} k_F^2\,\frac{\sin^2\delta_F}{\pi^2}\,\ln\left(\frac{M}{m}\right)\,,
\end{equation}
with $\delta_F$ the scattering phase shift at the Fermi momentum, 
reflecting the increase in Fermi-surface excitations that underlies the OC~\cite{Anderson:1967,Schmidt2018} [see
\App{ap:MG} for the derivation].

\begin{figure}[t]
	\centering
	\includegraphics[width=0.48\textwidth]{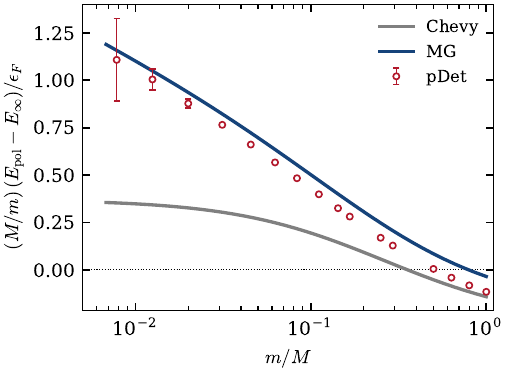}
	\caption{Deviation of the polaron energy from the static limit, multiplied by the mass ratio, for pDet [red
	circles], the Chevy ansatz [gray line] and the mass-gap description [blue line]. For pDet and MG,
	$E_\infty=-0.5\epsilon_F$ is Fumi's energy at unitarity; for the Chevy ansatz, $E_\infty$ is its own static limit,
	$E_{\infty,{\rm Chevy}}=-0.465\epsilon_F$.}
	\label{fig:dEpol}
\end{figure}

As a result, MG recovers Fumi's energy in the static limit~\cite{Fumi:1955},
${E_{\infty}=E_b-\int_0^{\epsilon_F}d\epsilon\,\delta(\epsilon)/\pi}$, with $\delta(\epsilon)$ the static scattering
phase shift and $E_b$ the bound-state energy (if present). At unitarity, ${E_{\infty}=-0.5\epsilon_F}$. The Chevy
ansatz, on the other hand, approaches a static-limit energy above the exact one, at unitarity
${E_{\infty,\mathrm{Chevy}}=-0.465\epsilon_F}$. 
We can analyze this behavior without sampling the derivative directly. \Fig{fig:dEpol} shows the secant slope
$(M/m)\,(E_{\mathrm{pol}}-E_{\infty})/\epsilon_F$ as a function of $m/M$, which for $m/M\to 0$ follows the
behavior of $(m\epsilon_F)^{-1}\,\mathrm{d}E_{\mathrm{pol}}/\mathrm{d}(1/M)$. 
For MG, the secant slope 
grows logarithmically, following \Eq{eq:P2_log}, while the Chevy ansatz reaches a plateau for large mass ratios. Remarkably, the pDet data follow the logarithmic growth predicted by MG, lying slightly below the MG curve.
pDet thus captures the full crossover, from short-range impurity-fermion correlations near mass balance to
low-energy particle-hole excitations near the Fermi surface for heavy impurities, and approaches Fumi's energy in the
static limit.
This logarithmic behavior is the energetic
signature of the OC.

\subsection{Quasiparticle weight}\label{sec:Z}

\begin{figure}[t]
	\centering
	\includegraphics[width=0.48\textwidth]{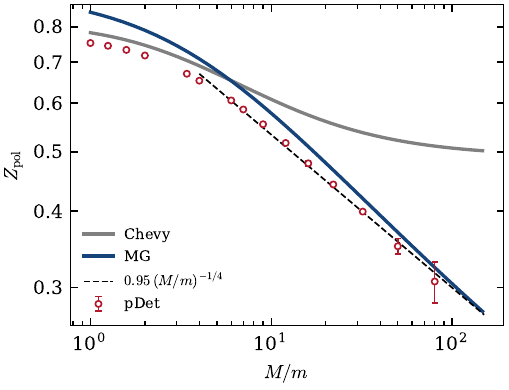}
	\caption{Quasiparticle weight $Z_\mathrm{pol}$ as a function of the mass ratio for the pDet algorithm [red
	circles], Chevy ansatz [gray line] and mass-gap description [blue line]. Dashed line: power law
	$Z_{\rm pol}=A\,(M/m)^{-1/4}$ predicted by the orthogonality catastrophe, with $A=0.95$ fitted to
	$9\le M/m\le 80$.
     Error bars include the statistical error and the dependence on the conformal-map parameter
	$\alpha$ and on the range of orders used in the extrapolation.}
	\label{fig:Zpol}
\end{figure}

Our results also confirm the predicted power-law decay of the quasiparticle weight towards the OC
[\Fig{fig:Zpol}], ${Z_{\rm pol}\propto(M/m)^{-\alpha_c}}$, with the exponent at unitarity given by
${\alpha_c=(\delta_F/\pi)^2=1/4}$~\cite{Rosch:1999,Chen2025Massgap}. The onset of the power-law regime depends on the
scattering length (see the Supplemental Material of Ref.~\cite{Chen2025Massgap}).
pDet follows this power law over a wide range of mass ratios: a fit of $Z_{\rm pol}\propto(M/m)^{-\alpha_c}$ to
$9\le M/m\le 80$ gives $\alpha_c=0.25(1)$, in agreement with the prediction.
In contrast, the Chevy ansatz does not capture this scaling, highlighting the importance of multiple particle-hole
excitations.

\subsection{Experimentally relevant mass ratios}\label{sec:exp}
\begin{table*}[t]
\caption{\label{tab:pdet_comparison}
Polaron energy ($E_{\mathrm{pol}}$) and quasiparticle weight ($Z_{\mathrm{pol}}$) at unitarity for experimentally
relevant impurity-to-bath mass ratios ${M_{\mathrm{K,Cs}}/m_{\mathrm{Li}}\approx7,\ 22}$. pDet results are
compared with the Chevy ansatz and the mass-gap description (MG). The pDet error bars include the statistical error and
the dependence on the conformal-map parameter $\alpha$ and on the range of orders used in the extrapolation to infinite
diagram order.}
\begin{ruledtabular}
\setlength{\tabcolsep}{9pt}
\begin{tabular}{c D{.}{.}{2.9} D{.}{.}{2.4} D{.}{.}{2.4} D{.}{.}{1.7} D{.}{.}{1.4} D{.}{.}{1.4}}
 & \multicolumn{3}{c}{$E_{\mathrm{pol}}/\epsilon_F$} & \multicolumn{3}{c}{$Z_{\mathrm{pol}}$} \\
\cline{2-4} \cline{5-7}
$M/m$
 & \multicolumn{1}{c}{pDet}
 & \multicolumn{1}{c}{Chevy}
 & \multicolumn{1}{c}{MG}
 & \multicolumn{1}{c}{pDet}
 & \multicolumn{1}{c}{Chevy}
 & \multicolumn{1}{c}{MG} \\
\hline
 7 & -0.45353(2) & -0.44465 & -0.44281 & 0.5863(8)  & 0.6386 & 0.6304 \\
22 & -0.46995(16) & -0.45289 & -0.46715 & 0.4421(10) & 0.5531 & 0.4666 \\
\end{tabular}
\end{ruledtabular}
\end{table*}

Our results are relevant to ongoing ultracold-atom experiments using $^{40,41}$K or $^{133}$Cs impurities immersed in
a $^6$Li Fermi bath~\cite{hennebichler2026,rautenberg2026}, 
corresponding to mass ratios
${M_{\mathrm{K}}/m_{\mathrm{Li}}\approx6.6}$--$6.8$ and ${M_{\mathrm{Cs}}/m_{\mathrm{Li}}\approx22.1}$. We present
results for $M/m=7$ and $22$.
For potassium impurities, the Chevy ansatz and the
mass-gap description give similar results for the polaron energy and quasiparticle weight, while pDet yields lower
values for both quantities. 
At the larger mass ratio, realized with cesium impurities, the Chevy ansatz differs
strongly from our results, whereas the mass-gap description is close to them, in particular for the polaron energy.
 We summarize our findings for these mass ratios in
Table~\ref{tab:pdet_comparison}.

\section{Conclusion}\label{sec:conclusion}
In this work, we extended the pDet algorithm to the mass-imbalanced Fermi polaron and followed the polaron from mass
balance towards the static limit, for mass ratios $1\le M/m\le 128$ and diagram orders up to $N=40$.

The large-order behavior of the diagrammatic series points to two competing singularities, which mark two regimes.
Near mass balance, the radius of convergence $R$ of the series coincides with the radius of convergence $R_3$ of the
three-body diagrams, in which the impurity scatters repeatedly between two bath fermions, and the polaron energy and
quasiparticle weight are close to the Chevy ansatz.
For heavy impurities, $R$ departs from $R_3$, which we attribute to a second singularity related to
low-energy particle-hole excitations near the Fermi surface, and our results approach the mass-gap theory. The
crossover between the two regimes also shows up in the polaron energy, whose maximum we relate, through a Tan-type
relation, to the competition between short-range impurity-fermion correlations and the recoil absorbed by
particle-hole excitations.

For heavy impurities, pDet captures two signatures of the orthogonality catastrophe (OC), both missed by the Chevy
ansatz: the polaron energy approaches Fumi's energy with a logarithmic correction, and the quasiparticle weight decays
as $(M/m)^{-\alpha_c}$ with $\alpha_c=0.25(1)$, in agreement with the predicted value $1/4$. 
For all mass ratios studied here, the series has a finite radius of convergence and can be resummed, so that pDet
captures the onset of the OC from the mobile side, despite being based on a perturbative expansion.
As the
mass ratio increases, however, the relevant excitations shift to longer imaginary times and higher orders, and higher
orders would be needed for a reliable extrapolation of the quasiparticle weight beyond $M/m\approx100$.

Several directions follow from this work. The physical origin of the second singularity remains to be clarified.
Extensions to finite impurity momentum, to the effective mass, and to two dimensions are within reach of the method,
and are directly relevant for current experiments with mass-imbalanced mixtures, where both the polaron regime and the
approach to the OC can be probed spectroscopically.

\vspace{2mm}
\section*{Acknowledgments}
We thank E. Dizer for his useful comments on the manuscript, and F. Chevy, X. Leyronas, R. Schmidt and F. Werner for fruitful discussions. E.R.R. and G.O. acknowledge support from the French Agence Nationale de la Recherche  (ANR) Collaborative project
ANR-25-CE47-6400 LowDCertif. 
K.V.H. acknowledges support from the ANR under grants ANR-21-CE30-0033 LODIS and ANR-26-CE47-6756 QUASIF. 
This work was granted
access to the HPC resources of TGCC under the 
AD010513635R3 and AD010513635R4 allocations supplied by GENCI (Grand \'Equipement National de Calcul Intensif). 
We have used AI assistance (Claude, Anthropic) in debugging the numerical codes  and in
proofreading the manuscript.

\section*{Data availability}
The data that support the findings of this article are not publicly available. The data are available from the authors upon reasonable request.

\appendix

\section{Propagators and diagrams}\label{ap:building}

\subsection{Propagators}\label{ap:buildingprop}

Here, we give the explicit expressions for the free propagators and the dressed vertex for the mass-imbalanced
system in the zero-range limit. By translation invariance, they depend only on the distance $r$ and the imaginary-time difference $\tau$
between their two ends.
 The free propagator of the impurity is
\begin{equation}
     G^{0}_{\downarrow}(r,\tau)=-\Theta(\tau)\,\ee^{\mu\tau}\left(\frac{M}{2\pi\tau}\right)^{3/2}\ee^{-\frac{Mr^2}{2\tau}}\,.
\end{equation}
As mentioned in the main text, $\mu$ is an auxiliary energy shift. In pDet, the backbone of every diagram contains
impurity propagators from imaginary time $0$ to $\tau$, so that the sampling weight of a configuration contains the
factor $\ee^{\mu\tau}$. Choosing $\mu$ close to the polaron energy therefore reduces the exponential decay of this
weight with $\tau$, so that the Markov chain samples long imaginary times efficiently. The results are converted to
any other value of $\mu$ with \Eq{eq:mushift}.

The free propagator of the bath fermions, with chemical potential $\epsilon_F=k_F^2/(2m)$, is 
\begin{align}
      G^{0}_{\uparrow}(r,\tau) =&-\Theta(s)\,\ee^{k_F^2s}\left(\frac{1}{4\pi s}\right)^{3/2}\ee^{-\frac{r^2}{4s}}
      -\frac{\sin\left(rk_F\right)}{4\pi^2 rs}\nonumber\\
     &+\frac{1}{8\pi^{3/2}s}\,\ee^{k_F^2s}\,\ee^{-\frac{r^2}{4s}}\,I(r,s)\,,\label{eq:free_FS}
\end{align}
with $s=\frac{\tau}{2m}$  and 
\begin{equation}
    I(r,s)=\frac{1}{\sqrt{|s|}}\,\Re\begin{cases}
       \mathrm{erf}\left(\sqrt{s}\,k_F-\ii\frac{r}{2\sqrt{s}}\right),&s>0\\[0.5em]
       -\ii\,\mathrm{erf}\left(\ii\sqrt{|s|}\,k_F-\frac{r}{2\sqrt{|s|}}\right), &s<0
       \end{cases}\ .
\end{equation}
For the numerical implementation of $G^0_\uparrow(r,\tau)$, one has to account for the behavior at small times and
short distances, where the direct evaluation of \Eq{eq:free_FS} is numerically unstable.
To this end, we use the Faddeeva function and
asymptotic expansions of \Eq{eq:free_FS} in these regimes.

The dressed vertex depends on the total momentum $\bp$ and the bosonic Matsubara frequency $\Omega$ of the
impurity-fermion pair, and is given by
\begin{equation}\label{eq:d_vertex}
  \left[\Gamma^0(\bp,\Omega)\right]^{-1}=\left[\tilde{\Gamma}^{0}(\bp,\Omega)\right]^{-1}-\bar{\Pi}(\bp,\Omega)\,.
\end{equation}
Here, the first term is the inverse vacuum two-body $T$-matrix,
\begin{equation}
  \left[\tilde\Gamma^0(\bp,\Omega)\right]^{-1}=\frac{m_r}{2\pi a}-\frac{m_r}{2\pi}
  \sqrt{\frac{m_r}{m_t}\bp^2-2m_r\left(\ii\Omega+\epsilon_F+\mu\right)}\,,
\end{equation}
where $m_t=M+m$ is the total mass of the pair and the square root is taken on the branch with non-negative real part.
The second term removes the contribution of bath states inside the Fermi sea, which are Pauli blocked,
\begin{equation}
    \bar{\Pi}(\bp,\Omega)=-\int\frac{d^3\bq}{(2\pi)^3}\,\frac{\Theta(k_F-|\bq|)}{\ii\Omega-\frac{\bq^2}{2m}
    -\frac{\left(\bq-\bp\right)^2}{2M}+\epsilon_F+\mu}\,.
\end{equation}
We then perform the Fourier transform numerically to obtain $\Gamma^0(r,\tau)$.

\subsection{Diagrams and determinants}\label{ap:buildingdet}

The self-energy is sampled in position space and imaginary time, ${X=(\tau,\br)}$. The contribution of the
$N$th-order diagrams can be written as
\begin{equation}\label{eq:sigma_N}
\Sigma_N(X)=\int dV_N\,B(V_N)\,\tilde{S}(V_N)\,,
\end{equation}
where ${V_N:=(X_1,X_1',\ldots,X_N,X_N')}$ is the space-time configuration of the diagram, with ${X_i=(\tau_i,\br_i)}$,
${X_1=0}$ and ${X_N'=X}$. The measure ${dV_N=dX_1'\,dX_2\,dX_2'\cdots dX_N}$ runs over all coordinates except $X_1$
and $X_N'$, with ${dX_i=d^3\br_i\,d\tau_i}$ and imaginary times in $(0,\infty)$.
 The zero-momentum self-energy
used in the main text is ${\Sigma_N(\tau)=\int d^3\br\,\Sigma_N(\br,\tau)}$. The backbone $B(V_N)$ [\Fig{fig:backbone}]
contains the dressed vertices and the free impurity propagators,
\begin{align}\label{eq:backbone}
   B(V_N)=\,&\Gamma^0(X_1'-X_1)\nonumber\\
   &\times\prod_{i=2}^{N}G^0_{\downarrow}(X_i-X_{i-1}')\,\Gamma^0(X_i'-X_i)\,.
\end{align}
For a given configuration $V_N$, the bath propagators connect the vertices of the backbone in all possible ways. The
sum over all these connections, i.e., over all topologies, including their fermionic signs, is given by a
determinant,
\begin{equation}
    S(V_N)=\det[A(V_N)],
\end{equation}
where the entries of the matrix $A$ are given by
\begin{equation}
    A_{ij}=\begin{cases}
        G^0_\uparrow(X_i-X'_j),&i\neq j+1\\
        0,&i=j+1
    \end{cases}\,.
\end{equation}
The condition ${A_{ij}=0}$ for ${i=j+1}$ excludes ladder diagrams already resummed in $\Gamma^0$. The cost of
evaluating $S(V_N)$ grows only polynomially with the order, in contrast to the factorial growth of the number of
topologies. Since the self-energy contains only one-particle-irreducible diagrams, the reducible contributions are
removed recursively,
\begin{equation}
    \tilde{S}(V_n)=S(V_n)-\sum_{k=1}^{n-1}\tilde{S}(V_k)\,S(V_n\setminus V_k)\, ,
\end{equation}
for ${n=1,\ldots,N}$, where $V_k$ contains the coordinates of the first $k$ dressed vertices $\Gamma^0$ and
$V_n\setminus V_k$ those of the remaining ones.
As a
consequence, the second-order contribution vanishes, ${\Sigma_{2}(\tau)=0}$, since the only remaining diagram at this
order is reducible. The first-order diagram, which corresponds to the Chevy ansatz, serves as the normalization
diagram for the stochastic sampling of the higher orders. We sample the self-energy with a set of Markov chains,
using the same updates as in Ref.~\cite{VanHoucke:2020}, and histogram the diagram order and the imaginary time. 
We refer to Ref.~\cite{VanHoucke:2020} for further details on pDet and its implementation.

%======================================================================================================================
\section{Statistical analysis}\label{ap:stat}

For each mass ratio, we sample the self-energy with 64 independent Markov chains. All statistical errors, including
those of derived quantities such as the radius of convergence, the polaron energy and the quasiparticle weight, are
obtained with the jackknife method, leaving out one chain at a time. For each jackknife sample, the whole analysis is
repeated: the determination of $E_{\rm pol}$, the fits of \Eq{eq:assympt}, the conformal mapping and the extrapolation
(\App{ap:extrap}). 
Since whole chains are left out, correlations between different orders and imaginary times, as well as
autocorrelations within each chain, are taken into account.

The errors of $E_{\rm pol}$ and $Z_{\rm pol}$ quoted in the figures and in Table~\ref{tab:pdet_comparison} combine, in quadrature, three contributions: the jackknife error of the extrapolated value, half the spread of the
results obtained with $\alpha=0.5$, $1$, $1.5$ and $2$ in \Eq{eq:conformal}, and half the difference between the
extrapolations to all orders $N\ge3$ and to $N\ge10$.

%======================================================================================================================
\section{Conformal mapping and extrapolation}\label{ap:extrap}

For each imaginary time $\tau$, the series $\sum_N\Sigma_N(\tau)z^{N-1}$ is re-expanded in powers of $w$ using
\Eq{eq:conformal}, truncated at order $N_{\max}$ and evaluated at $w_1$. 
Since the conformal map is linear in the coefficients and independent of $\tau$, one could alternatively re-expand the
frequency-domain contributions $\int d\tau\,\Sigma_N(\tau)\ee^{(E-\mu)\tau}$, with identical results.
The energy is then obtained by solving
\Eq{eq:Epol} with this mapped self-energy. 
The parameter $\alpha$ determines the region of the $z$ plane that is mapped onto the unit disk $|w|<1$, in which the
re-expanded series converges: for $\alpha=1$, it is the half-plane ${\rm Re}\,z>-R$, and for $\alpha=2$, the whole
plane cut along $(-\infty,-R]$.
We use $\alpha=1$, and $\alpha=0.5$, $1.5$ and $2$ to estimate the dependence on $\alpha$.

We fit \Eq{eq:fit} to all orders $3\le N\le N_{\max}$, weighted with the statistical errors, with $0\le c_1\le 3$ and
$1/2\le c_2\le 10$. 
We minimize $\chi^2$ with respect to all parameters as follows. For given $c_1$ and $c_2$, the remaining parameters enter
linearly, and their optimal values follow from a linear least-squares fit. We then search for the values of $c_1$
and $c_2$ that minimize the resulting $\chi^2$ within the bounds, first on a grid and then by a local refinement
around its best point, recomputing the linear parameters at each step. The search stops when $\chi^2$ no longer
decreases.
To check the dependence
on the fit range, we repeat the fit for $N\ge 10$. The quasiparticle weight is obtained in the same way from
\Eq{eq:Zpol}, with all orders evaluated at the extrapolated energy $E_{\rm pol}$ of the same jackknife sample. How the
dependence on $\alpha$ and on the fit range enters the error bars is described in \App{ap:stat}.

\section{Radius of convergence of the three-body diagrams}\label{ap:R3}

In this appendix, we obtain the convergence radius $R_3$ of the three-body diagrams analytically and compare it
with the pDet results of \Sec{sec:resum}. The radius $R_3$ is determined by the eigenvalues of the scale-invariant
Skorniakov--Ter-Martirosian (STM) kernel~\cite{STM1957} at $a=\infty$ and $E=0$, which are known in closed form for
arbitrary mass ratio~\cite{Efimov1973,Helfrich2010}. We outline the main steps below for completeness.

Increasing the order of a three-body diagram [\Fig{fig:three_body}(a)] by one adds one exchange of a fermion between the
impurity-fermion pair and the second fermion, the spectator. These diagrams are generated by iterating the
STM equation~\cite{STM1957,Petrov2003}. For the impurity and two fermions (2+1) at
total momentum zero and energy $E$, it reads~\cite{Pricoupenko2011,Petrov2017}
\begin{align}
  &\frac{m_r}{2\pi}\left[\frac{1}{a}-\sqrt{2m_r\left(\frac{\bq^2}{2m_s}-E\right)}\,\right]F(\bq)\nonumber\\
  &\qquad=\int\frac{d^3\bk}{(2\pi)^3}\,
  \frac{F(\bk)}{\frac{\bq^2}{2m}+\frac{\bk^2}{2m}+\frac{(\bq+\bk)^2}{2M}-E}\,,\label{eq:STM_full}
\end{align}
where $\bq$ is the momentum of the spectator, ${m_r=mM/(m+M)}$ is the reduced mass of the pair, and
${m_s=m(m+M)/(2m+M)}$ the reduced mass of the spectator and the pair. The left-hand side contains the inverse of the
two-body $T$-matrix of the pair, at the energy left over by the spectator. The right-hand side describes the exchange
of a fermion: the fermion that was the spectator becomes part of the pair, and vice versa.

In the medium, \Eq{eq:STM_full} is modified by Pauli blocking ($|\bk|>k_F$) and by the energy available to the three
particles, which is of order $\epsilon_F$. Both effects only matter at momenta of order $k_F$. The kernel itself has,
however, no intrinsic scale: its eigenfunctions at unitarity and $E=0$ are power laws, which extend to momenta
arbitrarily larger than $k_F$. The high-order contributions are therefore dominated by momenta much larger than $k_F$,
i.e., by configurations in which the three particles are much closer to each other than $1/k_F$, in line with the
scale-invariance argument of Ref.~\cite{VanHoucke:2020}. In this regime, the Fermi sea and the energy are irrelevant,
and the large-order behavior is determined by the vacuum kernel at $E=0$. In the $s$-wave channel, it acts on $F(q)$ as
\begin{equation}\label{eq:STM}
  (KF)(q) = -\frac{2\pi}{m_r q}\sqrt{\frac{m_s}{m_r}}
  \int\frac{d^3\bk}{(2\pi)^3}\,
  \frac{F(k)}{\frac{\bq^2}{2m}+\frac{\bk^2}{2m}+\frac{(\bq+\bk)^2}{2M}}\,,
\end{equation}
where the minus sign stems from the exchange of the two fermions.
At order $N$, three-body contributions involve $K^N$,
so that their large-order behavior is determined by the spectrum of $K$. Since $K$ is scale invariant, power laws are eigenfunctions. 
We write them as $F_s(q)=q^{s-2}$, with $s$ a complex exponent, and define the corresponding eigenvalue $\lambda(s)$
through
\begin{equation}\label{eq:eigen}
  (KF_s)(q)=\lambda(s)\,F_s(q)\,.
\end{equation}
Performing the angular integration and the integral over $k$, one obtains
\begin{equation}\label{eq:lambda_s}
  \lambda(s) = -\frac{2}{\sin 2\theta}\,\frac{\sin(\theta s)}{s\cos(\pi s/2)}\,,\qquad
  \sin\theta=\frac{m}{m+M}\,,
\end{equation}
in agreement with Refs.~\cite{Efimov1973,Helfrich2010} [Eq.~(11) of Ref.~\cite{Efimov1973} with the fermionic sign
and $\alpha=\pi/2-\theta$, and Eq.~(40) of Ref.~\cite{Helfrich2010} with $\nu\to s-1$ and the exchange term of
opposite sign].
For identical bosons instead of fermions, the sign is reversed and a factor of two appears from the two exchange
terms. 
The spectrum of $K$ is
continuous. After the substitution $G(q)=q^{3/2}F(q)$, the kernel is symmetric, and its eigenfunctions are $F_s$ with
$s=\ii\nu$, $\nu$ real, with real eigenvalues
\begin{equation}\label{eq:lambda_nu}
  \lambda(\ii\nu)=-\frac{2}{\sin 2\theta}\,\frac{\sinh(\theta\nu)}{\nu\cosh(\pi\nu/2)}\,.
\end{equation}
Their absolute value is largest at $\nu=0$, where ${\lambda(0)=-2\theta/\sin 2\theta}$. The radius of convergence of the
three-body diagrams is therefore
\begin{equation}\label{eq:R3}
  R_3=\frac{1}{|\lambda(0)|}=\frac{\sin 2\theta}{2\theta}\,,
\end{equation}
and the negative sign of $\lambda(0)$ implies that their contributions alternate in sign.

In the medium, the total momentum of the three particles is nonzero and the $s$-wave channel is not sufficient a
priori. For angular momentum $\ell$, however, the angular integration in \Eq{eq:STM} contains an additional Legendre
polynomial $P_\ell$, with $|P_\ell|\le1$. The kernel in channel $\ell$ is thus bounded in absolute value by the
$s$-wave kernel, and higher $\ell$ give larger radii of convergence. The $s$-wave channel therefore determines $R_3$.

\begin{figure}[t]
	\centering
	\includegraphics[width=0.48\textwidth]{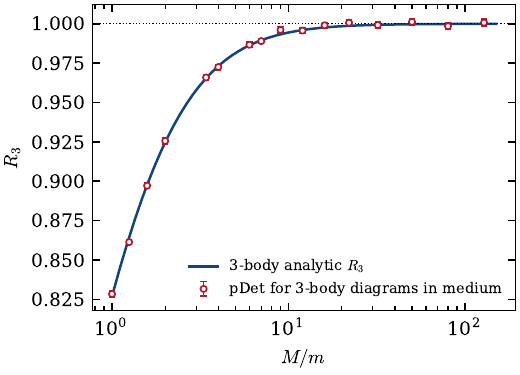}
		\caption{Radius of convergence of the three-body diagrams as a function of the mass ratio. Line: \Eq{eq:R3}.
	Symbols: pDet restricted to these diagrams.  $R_3$ is obtained from a fit over the orders $10\le N\le N_{\max}$, with $N_{\max}=30$ ($N_{\max}=40$ for $M/m\ge 50$).}
		\label{fig:R3_pdet}
\end{figure}

\Fig{fig:R3_pdet} compares \Eq{eq:R3} with the pDet results for the three-body diagrams, obtained from a fit of
$\ln|\Sigma_N(\Omega=0)|=A-N\ln R_3-\frac{3}{2}\ln N+b_1/N+b_2/N^2$ to the orders $10\le N\le N_{\max}$, where $b_1$
and $b_2$ account for the subleading corrections.
 The two agree for all mass ratios. We have moreover verified that these pDet results
agree order by order with a deterministic evaluation of the same diagrams, for $N\le 30$ and within the statistical
errors.

%%%%%%%%%%%%%%%%%%%%%%%%%%%%%%%%%%%%%%
\section{Tan-type Relation}\label{ap:tan}
Applying the Hellmann--Feynman theorem to the Fermi polaron Hamiltonian, Eq.~\eqref{eq:ham}, results in:
\begin{align}
\frac{\mathrm{d}E}{\mathrm{d}(1/M)}&=\braket{\frac{\mathrm{d}\hat{H}}{\mathrm{d}(1/M)}}\nonumber\\
    &= \frac{1}{2}\sum_{|k_i|<\Lambda}\bk^2\braket{\hat{d}^\dagger_{\bk}\hat{d}_{\bk}}+\braket{\hat{V}}\partial_{1/M}g\nonumber\\
    &= \frac{1}{2}\int_{|k_i|<\Lambda}\frac{d^3\bk}{(2\pi)^3}\bk^2n_I(\bk)+gm_r\braket{\hat{V}}\label{eq:ap_E}
\end{align}
where $\hat{V}:=\frac{1}{\mathcal{V}}\sum_{\bk,\bk',\bq}\hat{c}^\dagger_{\bk-\bq}\hat{d}^\dagger_{\bk'+\bq}\hat{d}_{\bk'}\hat{c}_{\bk}$ and we used Eq.~\eqref{eq:coupling} for the mass dependence of the bare coupling. 
Here, $E=E_{\mathrm{FS}}+E_{\mathrm{pol}}$ is the total energy, with $E_{\mathrm{FS}}$ the Fermi-sea energy which depends neither on $M$ nor on $a$. 
Taking into account Tan's adiabatic relation ${\mathrm{d}E/\mathrm{d}(-1/a)=C/(8\pi m_r)}$~\cite{TAN20082971}, we find that
\begin{align}
   g\braket{\hat{V}}&= \frac{C}{4m_r^2}\frac{1}{g}\nonumber\\
   &=\frac{C}{4m_r}\left[\frac{1}{2\pi a}-\int_{|k_i|<\Lambda}\frac{d^3\bk}{(2\pi)^3}\frac{2}{\bk^2}\right]\,.
\end{align}
Inserting the previous result into Eq.~\eqref{eq:ap_E} yields Eq.~\eqref{eq:tan_M}.  
The divergence of the bare coupling cancels the divergence from the large-momentum tail of the impurity kinetic energy.

\subsection{Chevy ansatz}\label{ap:chevy}
The variational wave function of the Chevy ansatz with polaron energy $E_{\mathrm{pol}}^{(\mathrm{C})}$ and quasiparticle weight $Z_{\mathrm{pol}}^{(\mathrm{C})}$ has the form:
\begin{equation}
\ket{\mathrm{P}(\bp)}=\sqrt{Z_{\mathrm{pol}}^{(\mathrm{C})}}\hat{d}^\dagger_{\bp}\ket{\Omega}+\sum_{|\bk|>k_F,|\bq|<k_F}\alpha_{\bk\bq}^{(\bp)}\hat{c}^\dagger_{\bk}\hat{c}_{\bq}\hat{d}^{\dagger}_{\bp+\bq-\bk}\ket{\Omega}
\end{equation}
with $\ket{\Omega}=\ket{0}\otimes\ket{\mathrm{FS}}$ 
the state without impurity and with a filled Fermi sea
 $\ket{\mathrm{FS}}=\prod_{|\bk|<k_F}\hat{c}^{\dagger}_{\bk}\ket{0}$ and $\alpha_{\bk\bq}^{(\bp)}$ the variational parameters corresponding to the dressing cloud of the polaron. The momentum distribution of the impurity is then (at zero total momentum)
\begin{equation}
n_I(\bp)=\mathcal{V}Z_{\mathrm{pol}}^{(\mathrm{C})}\delta_{\bp,0}+\mathcal{V}\sum_{|\bk|>k_F,|\bq|<k_F}|\alpha_{\bk\bq}|^2\delta_{\bp,\bq-\bk}
\end{equation}
with $\alpha_{\bk\bq}\equiv\alpha_{\bk\bq}^{(\mathbf{0})}$ and
\begin{equation}
   |\alpha_{\bk\bq}|^2= \frac{Z_{\mathrm{pol}}^{(\mathrm{C})}}{\mathcal{V}^2}\left[\frac{\Gamma^0(\bq,\Omega=\Omega_{\bq})}{\frac{(\bq-\bk)^2}{2M}+\frac{\bk^2}{2m}-\frac{\bq^2}{2m}-E_{\mathrm{pol}}^{(\mathrm{C})}}\right]^2\,,
\end{equation}
where  ${\ii\Omega_\bq=E_{\mathrm{pol}}^{(\mathrm{C})}-\mu+\bq^2/(2m)-\epsilon_F}$ comes
from the analytic continuation.

The contact is then obtained through:
\begin{equation}
    C^{(\mathrm{C})}=(2m_r)^2Z_{\mathrm{pol}}^{(\mathrm{C})}\frac{1}{\mathcal{V}}\sum_{|\bq|<k_F}\left[\Gamma^0(\bq,\Omega=\Omega_\bq)\right]^2\,.
\end{equation}
The derivative of the polaron energy can now be calculated through the Tan-type relation. Note that in the static limit, the derivative takes a finite value, such that one can make the expansion for heavy impurities:
\begin{equation}
E_{\mathrm{pol}}^{(\mathrm{C})}\stackrel{1/M\to0}{=} E_{\infty,\mathrm{Chevy}}+\left.\frac{\mathrm{d}E_{\mathrm{pol}}^{(\mathrm{C})}}{\mathrm{d}(1/M)}\right|_{M=\infty}\frac{1}{M}+O(1/M^2)\,.
\end{equation}

\subsection{Mass-Gap Description}\label{ap:MG}

Applying the Lee--Low--Pines transformation~\cite{Lee:1953} to the Hamiltonian~\eqref{eq:ham} decouples the degrees of freedom of the impurity and introduces an interacting term for the Fermi sea, $\hat{H}_{\mathrm{int}}=\frac{1}{2M}\sum_{\bk\bk'}(\bk\cdot\bk')\hat{c}^{\dagger}_\bk\hat{c}^{\dagger}_{\bk'}\hat{c}_{\bk'}\hat{c}_{\bk}$. Performing a Hartree--Fock approximation to this term yields the quadratic Hamiltonian of the mass-gap description at zero total momentum~\cite{Chen2025Massgap}: 
\begin{align} \label{eq:gapped-Hamiltonian}
    \hat{\mathcal{H}}_{\mathrm{MG}}=& \sum_{|\mathbf{q}|< k_F} \left[\frac{\mathbf{q}^2}{2M} +\left(\frac{\mathbf{q}^2}{2m} - \frac{\mathbf{q}^2}{2M}\right)\hat{c}^{\dagger}_{\mathbf{q}}\hat{c}_{\mathbf{q}}\right]\nonumber\\
    &+\sum_{|\mathbf{k}|>k_F} \left(\frac{\mathbf{k}^2}{2m} + \frac{\mathbf{k}^2}{2M}\right)\hat{c}^{\dagger}_{\mathbf{k}}\hat{c}_{\mathbf{k}}\nonumber\\
    &+ \frac{g}{\mathcal{V}} \sum_{\mathbf{k},\mathbf{k}'} \hat{c}^{\dagger}_{\mathbf{k}}\hat{c}_{\mathbf{k}'} \,.
\end{align}
In $\hat{\mathcal{H}}_{\mathrm{MG}}$, both particles above and holes below the Fermi surface carry the recoil energy
$k^2/2M$, so that particle-hole excitations at the Fermi surface are gapped by ${\Delta(M)=k_F^2/M}$.
% Note that the mass-gap Hamiltonian averages over the recoil energy such that the effective result gives a gapped dispersion for the Fermi sea, where the gap is ${\Delta(M)=k_F^2/M}$. 
Since $\hat{\mathcal{H}}_{\mathrm{MG}}$ depends explicitly on $M$ and $|\widetilde{\mathrm{FS}}\rangle$ is its exact
ground state, the Hellmann--Feynman theorem applies directly. Applying it together with the adiabatic
relation~\cite{TAN20082971} and the regularization of the bare coupling yields
\begin{align}
\frac{\mathrm{d}E_{\mathrm{pol}}^{(\mathrm{MG})}}{\mathrm{d}(1/M)}=&\braket{\frac{\mathrm{d}\hat{\mathcal{H}}_{\mathrm{MG}}}{\mathrm{d}(1/M)}}\nonumber\\
    =&\frac{1}{2}\sum_{|\mathbf{q}|< k_F}\mathbf{q}^2\left[1- \braket{\hat{c}^{\dagger}_{\mathbf{q}}\hat{c}_{\mathbf{q}}}\right]+\frac{1}{2}\sum_{\substack{|\mathbf{k}|>k_F\\|k_i|<\Lambda}} \mathbf{k}^2\braket{\hat{c}^{\dagger}_{\mathbf{k}}\hat{c}_{\mathbf{k}}}\nonumber\\
    &+ \frac{C^{(\mathrm{MG})}}{8\pi a}-\frac{1}{2\mathcal{V}}\sum_{|k_i|<\Lambda}\frac{C^{(\mathrm{MG})}}{\bk^2}\,.
\end{align}
The expectation value is taken with respect to $|\widetilde{\text{FS}}\rangle$. As for the Chevy ansatz, the UV divergences from the bare coupling and kinetic energy cancel.

Using Eq.~\eqref{eq:np_MG} we obtain the expression:
\begin{equation}
\frac{\mathrm{d}E_{\mathrm{pol}}^{(\mathrm{MG})}}{\mathrm{d}(1/M)}=\frac{1}{2}\frac{1}{\mathcal{V}}\sum_{\bk}\bk^2\left[n_{\mathrm{MG}}(\bk)-\frac{C^{(\mathrm{MG})}}{\bk^4}\right]+\frac{C^{(\mathrm{MG})}}{8\pi a}\,.
\end{equation}
We numerically evaluate $C^{(\mathrm{MG})}$ through the adiabatic relation ${C^{(\mathrm{MG})}=8\pi m_r\,\mathrm{d}E_{\mathrm{pol}}^{(\mathrm{MG})}/\mathrm{d}(-1/a)}$.

In contrast to the Chevy ansatz, the energy cannot be expanded around the static limit, since the derivative diverges at this point. To analyze the divergence, we evaluate the derivative of the polaron energy computed through the in-medium scattering phase-shift $\tilde{\delta}(\epsilon)$. 
The polaron energy is given by
\begin{equation}\label{ap:eq_Fumi}
E_{\mathrm{pol}}^{(\mathrm{MG})} = -\int_0^{\epsilon_F} \frac{\tilde{\delta}(\epsilon)}{\pi}\, d\epsilon + E_b\,,
\end{equation}
where $\tilde{\delta}(\epsilon) = \mathrm{Im}\ln \tilde{T}(\epsilon)$ and $\tilde{T}(\epsilon)=\frac{2\pi^2}{\mathcal{V}}\frac{1}{F(\epsilon)}$,
\begin{align} \label{eq:new-T-matrix}
    F(\epsilon) = &\ m_{p}k_pL_p- m_{h}k_hL_h+ \frac{4m_{p}m_{h}k_F}{M}\nonumber \\
    & + \frac{\pi m_{p}}{a} + \ii\pi m_{p} k_p \,,
\end{align}
with $m_{p}=mM/(M+m)$, $m_{h}=mM/(M-m)$, ${k_{p,h}=\sqrt{2m_{p,h}\epsilon}}$ and ${L_{p,h}=\ln\left(\frac{k_{p,h}+k_F}{k_{p,h}-k_F}\right)}$. For more details, see the Supplemental Material of Ref.~\cite{Chen2025Massgap}.

Taking the derivative of Eq.~\eqref{ap:eq_Fumi} yields:
\begin{align}
\frac{\mathrm{d}E_{\mathrm{pol}}^{(\mathrm{MG})}}{\mathrm{d}(1/M)} =& \frac{1}{\pi}\int_0^{\epsilon_F}\frac{1}{|F(\epsilon)|^2}\mathrm{Im}\left\{F^*(\epsilon)\partial_{1/M}F(\epsilon)\right\} d\epsilon\nonumber \\
&+ \partial_{1/M}E_b\,.  \label{ap:eq_dE} 
\end{align}
where the derivative of $F(\epsilon)$ follows:
\begin{align}
  \partial_{1/M}F(\epsilon)=&-m_p^2\left[\frac{3}{2}k_p\left(L_p+\ii\pi\right)-\frac{k_p^2k_F}{k_p^2-k_F^2}+\frac{\pi}{a}\right]\nonumber\\
  &-m_h^2\left[\frac{3}{2}k_hL_h-\frac{k_h^2k_F}{k_h^2-k_F^2}\right]\nonumber\\
  &+4k_Fm_hm_p\left(1+\frac{2m_pm_h}{M^2}\right)\label{ap:eq_dF}
\end{align}
Equation~\eqref{ap:eq_dF} has two poles located at ${\epsilon_\pm=\epsilon_Fm/m_{p,h}=\epsilon_F(1\pm m/M)}$.

In Eq.~\eqref{ap:eq_dE} the derivative of the bound state energy remains finite in the static limit and will be dropped from now on.   

In the static limit:
\begin{subequations}
\begin{align}
F_\infty(\epsilon)=&\frac{\pi m}{a} + \ii\pi m \sqrt{2m\epsilon}\\
\partial_{1/M}F(\epsilon)\stackrel{M\to\infty}{=}&-m^2\left[3kL_k-\frac{2k^2k_F}{k^2-k_F^2}+\frac{\pi}{a}-4k_F\right]\notag\\
  &-\frac{3}{2}\ii\pi km^2\,.
\end{align}
\end{subequations}
Here, $k=\sqrt{2m\epsilon}$ and ${L_k=\ln\left(\frac{k+k_F}{k-k_F}\right)}$.
Note that $\mathrm{Re}\{\partial_{1/M}F(\epsilon)|_{M\to\infty}\}$ has a simple pole at $k=k_F$, which dominates the
integral. The derivative therefore inherits a divergence of the form
\begin{align}
\frac{\mathrm{d}E_{\mathrm{pol}}^{(\mathrm{MG})}}{\mathrm{d}(1/M)}&\stackrel{M\to\infty}{\sim}\frac{\mathrm{Im}\left\{F^*_{\infty}(\epsilon_F)\right\}}{\pi|F_{\infty}(\epsilon_F)|^2}\int_{\epsilon_F-\eta}^{\epsilon_F}\mathrm{Re}\left\{\partial_{1/M}F(\epsilon)\right\} d\epsilon\nonumber\\
   &\sim-\frac{k_F^2\sin^2\delta_F}{\pi^2}\int_{\epsilon_F-\eta}^{\epsilon_F}\frac{d\epsilon}{\epsilon-\epsilon_F}\,,\label{ap:eq_dEinf}
\end{align}
where we used $\cot(\delta_F)=-1/(k_Fa)$, ${\sin^2\delta_F=k_F^2/(a^{-2}+k_F^2)}$ and introduced $\eta\ll\epsilon_F$ as a cutoff. 
Consequently, the derivative diverges in the static limit, due to contributions near the Fermi surface.

In order to find the asymptotic divergence, we can directly reduce our analysis to the dominating terms in
Eq.~\eqref{ap:eq_dF}, i.e., the pole contributions. Of the two poles, only ${\epsilon_-=\epsilon_F(1-m/M)}$ lies
inside the integration interval $[0,\epsilon_F]$. To treat it separately, we split the integration over the energy
with a cutoff ${m/M\ll\eta/\epsilon_F\ll1}$:
%In order to find the asymptotic divergence, we can directly reduce our analysis to the dominating terms in Eq.~\eqref{ap:eq_dF}, i.e., the pole contributions. For this, we separate the integration over the energy by introducing a cutoff ${m/M\ll\eta/\epsilon_F\ll1}$, such that we can consider the pole of Eq.~\eqref{ap:eq_dF}, located at ${\epsilon_-=\epsilon_F(1-m/M)}$, separately. Equation~\eqref{ap:eq_dF} has two poles, but only $\epsilon_-$ is inside the integration interval ${\epsilon\in[0,\epsilon_F]}$. By introducing the cutoff we obtain, 
\begin{align}\label{ap:eq_del}
 \int_0^{\epsilon_F} \partial_{1/M}\tilde{\delta}(\epsilon)\, d\epsilon =&\int_0^{\epsilon_F-\eta} \partial_{1/M}\tilde{\delta}(\epsilon)\, d\epsilon\nonumber\\
 &+\int_{\epsilon_F-\eta}^{\epsilon_F} \partial_{1/M}\tilde{\delta}(\epsilon)\, d\epsilon  \,. 
\end{align}
Since the pole is located in $\epsilon_F-\eta<\epsilon_-\leq\epsilon_F$, we can directly take the limit $m/M\to0$ in the first integral, see Eq.~\eqref{ap:eq_dEinf}, such that
\begin{equation}\label{ap:eq_int1}
\int_0^{\epsilon_F-\eta} \frac{\partial_{1/M}\tilde{\delta}(\epsilon)}{\pi}d\epsilon\sim -\frac{k_F^2\sin^2\delta_F}{\pi^2}\ln\left(\frac{\epsilon_F}{\eta}\right)+O(1) 
\end{equation}
For the second term in Eq.~\eqref{ap:eq_del}, we perform the change of variable ${\epsilon = \epsilon_F (1 - xm/M )}$ such that ${x\in[0,\,\eta M/(m\epsilon_F)]}$  and the poles of the derivative
of $F(x)$ are now located at $x_\pm = \pm1$. Near $\epsilon\to\epsilon_F$ the pole terms in Eq.~\eqref{ap:eq_dF} simplify to:
\begin{align}
    \frac{m_p^2k_p^2k_F}{k_p^2-k_F^2}&=-\frac{mk_F}{1+x}M+O(1)\,,\\
    \frac{m_h^2k_h^2k_F}{k_h^2-k_F^2}&=\frac{mk_F}{1-x}M+O(1)\,,
\end{align}
where $O(1)$ denotes the order in $M$. In the interval ${\epsilon_F-\eta<\epsilon<\epsilon_F}$, it follows then
\begin{align}
  \partial_{1/M}F(x)\approx&\frac{2mk_Fx}{1-x^2}M+O(1)\,,
\end{align}
and
\begin{align}\label{ap:eq_int2}
-\int_{\epsilon_F-\eta}^{\epsilon_F} \frac{\partial_{1/M}\tilde{\delta}(\epsilon)}{\pi}\, d\epsilon\approx \frac{k_F^2\sin^2\delta_F}{\pi^2}\ln\left(\frac{\eta M}{m\epsilon_F}\right)\,,
\end{align}
where we used ${\mathrm{PV}\int_0^{X}x/(1-x^2)\,dx=-\ln(X^2-1)/2}$ and considered ${1\ll\eta M/(m\epsilon_F)}$.

Joining the results of Eqs.~\eqref{ap:eq_int1} and~\eqref{ap:eq_int2} the cutoff drops out, and we recover  Eq.~\eqref{eq:P2_log}:
\begin{equation}
\frac{\mathrm{d}E_{\mathrm{pol}}^{(\mathrm{MG})}}{\mathrm{d}(1/M)}\stackrel{M\to\infty}{\sim}\frac{k_F^2\sin^2\delta_F}{\pi^2}\ln\left(\frac{M}{m}\right)\,.
\end{equation}
As a consequence, for a heavy impurity it follows:
\begin{equation}  E_{\mathrm{pol}}^{(\mathrm{MG})}\stackrel{M\to\infty}{=} E_\infty+\frac{k_F^2\sin^2\delta_F}{\pi^2}\ln\left(\frac{M}{m}\right)\frac{1}{M}+O(1/M)\,.
\end{equation}

\bibliographystyle{apsrev4-2}
\bibliography{main}
\end{document}